\documentclass{article}
\usepackage[left=2cm,top=2cm,right=2cm,bottom=2cm]{geometry}
\usepackage{appendix}
\usepackage{graphicx,xcolor} 
\usepackage{amsmath,amssymb}
\usepackage{hyperref}

\newtheorem{remark}{Remark}
\newcommand{\ptl}{\partial}
\newcommand{\rmU}{{\mathbf{U}}}
\newcommand{\rmB}{{\mathbf{B}}}
\newcommand{\rmK}{{\mathbf{K}}}

\newcommand{\rmV}{{\rm{V}}}
\newcommand{\rmP}{{\mathbf{P}}}
\newcommand{\rmG}{{\mathbf{G}}}

\newcommand{\rmZ}{{\rm{Z}}}
\newcommand{\rmW}{{\rm{W}}}
\newcommand{\rmY}{{\rm{Y}}}
\newcommand{\rmE}{{\rm{E}}}
\newcommand{\rmM}{{\mathbf{M}}}
\newcommand{\rmI}{{\mathbf{I}}}
\newcommand{\rmL}{{\mathbf{L}}}
\newcommand{\rmOE}{{\mathbf{OE}}}
\newcommand{\lk}{{\tilde k}}

\title{Continuous diffraction problems as inner solutions of discrete diffraction problems}
\author{A.~I.~Korolkov, R.~C.~Assier, A.~V.~Kisil}
\begin{document}
\maketitle

\begin{abstract}
We study the continuum limit of discrete diffraction problems on a square lattice using a combination of Wiener–Hopf techniques and matched asymptotic expansions. We use the close structural analogy between discrete and continuous Wiener–Hopf formulations. The approach is first demonstrated for diffraction by a half-plane, where both the discrete and continuous problems admit explicit solutions. By reformulating the discrete Wiener–Hopf problem as an ordinary differential equation, we show that the corresponding continuous diffraction problem arises naturally as the inner asymptotic solution, while the outer solution is governed by a discrete Laplace problem. Matching these asymptotic regimes yields explicit relations between discrete and continuous solutions and provides leading-order correction terms.
The same methodology is then extended to diffraction by a finite strip. Using the spectral equation method, both the continuous and discrete problems are reduced to matrix ordinary differential equations with rational coefficients. Then the limit is built using the method of matched asymptotics. Finally, we discuss applications to numerical methods and demonstrate how canonical discrete diffraction problems can be employed to construct correction terms that enhance the accuracy of numerical approximations in the vicinity of edges and corners.    
\end{abstract}

\section{Introduction}
Discrete diffraction problems have attracted considerable attention due to their applications in photonic crystals \cite{Zheludev2010}, acoustic metamaterials \cite{Ma2016}, lattice dynamics \cite{Nieves_21}, and fracture mechanics \cite{Mass_spring_review}, as well as their role as discrete counterparts of classical wave scattering problems. In many applications, the lattice spacing $h$ is small compared with the characteristic wavelength, and one naturally expects the discrete model to recover the behaviour of the corresponding continuous problem as $h\to 0$. Understanding this continuum limit is important for both physical and mathematical reasons. From a practical perspective, it justifies the use of continuum theories to describe wave propagation in structured media. From a theoretical viewpoint, it provides a rigorous connection between discrete and continuous diffraction theories, allowing analytical results derived on lattices to be interpreted in terms of their continuous counterparts. Moreover, discrete diffraction problems often admit exact solutions and algebraic structures that are unavailable in the continuous setting, making the continuum limit a valuable tool for transferring insights between the two theories and for quantifying lattice-induced effects that persist at finite scales.

Usually, such problems are approached from a classical numerical analysis perspective \cite{Strikwerda2004}. First, the problem is formulated in some appropriate Sobolev space, then, the consistency of the discrete problem is established, followed by a proof of stability. Convergence follows from the latter, and error estimates are derived.  In the presence of corners, however, the approximation error typically deteriorates and the framework must be modified accordingly \cite{ChaumontFrelet2018}. In \cite{SHARMA2017}, this approach is applied to a discrete half-plane diffraction problem on a square lattice.

In the present work, we adopt a different approach inspired by \cite{Korolkov2025}, where an analogy between the Wiener--Hopf formulations of discrete and continuous diffraction problems was established. Building on the ideas of \cite{CRIGHTON200151}, we show that a discrete Wiener--Hopf problem can be reduced to its continuous counterpart by means of matched asymptotic expansions. In this framework, the continuous diffraction problem emerges naturally as the inner solution of the corresponding discrete problem. Although the method of matched asymptotic expansions in the context of Wiener--Hopf equations is discussed in \cite{CRIGHTON200151}, the presentation is largely heuristic. We address this issue by linking the Wiener--Hopf problem to an ordinary differential equation with rational coefficients, for which a well-developed asymptotic theory is available \cite{Olver2014,Nayfeh2000}. As a result, we not only establish the continuum limit itself but also derive the leading asymptotic terms relating the discrete and continuous problems. An additional advantage of the proposed approach is that it extends naturally to matrix Wiener--Hopf problems, whereas \cite{CRIGHTON200151} is restricted to scalar equations.  

The framework is first demonstrated for the half-plane problem, for which both the discrete and continuous formulations can be solved analytically. We then consider the substantially more challenging problem of diffraction by a finite strip. Using the spectral-equation method \cite{Shanin2003}, both the discrete and continuous problems are reduced to matrix ordinary differential equations, known as spectral equations, and an asymptotic theory is developed for the resulting systems. To the best of the authors' knowledge, the spectral equation for the discrete strip problem is derived here for the first time. Moreover, we show that it is a matrix Fuchsian equation with six regular singular points. This observation opens an alternative route for the analytical study of the problem through methods originating in differential Galois theory \cite{Khovanskii2014}. We also solve the spectral equation numerically and verify that its solution agrees closely with that of the original diffraction problem. 

Finally, we briefly discuss an alternative extension of the matched-asymptotic framework from the half-plane to the strip problem based on the diffraction (Schwarzschild) series approach \cite{Schwarzschild1901,Shanin2003a}. This approach was introduced into the Wiener--Hopf setting for continuous problems in \cite{Kisil2018} and subsequently extended to discrete diffraction problems in \cite{medvedeva2024diffraction}. 

For both the continuous and discrete settings, we consider Dirichlet problems for the corresponding edge Green's functions. These lead to homogeneous Wiener--Hopf problems and, consequently, to simpler ordinary differential equations (spectral equations) with fewer singular points. The solution of the classical plane-wave diffraction problem can then be recovered via an embedding formula \cite{craster2003embedding}, which was recently reformulated within the Wiener--Hopf framework in \cite{Korolkov2024} and subsequently extended to discrete lattice problems in \cite{Korolkov2025}. 

The paper is organised as follows. In Section~\ref{sec:2}, we introduce the half-plane diffraction problem and use it as a model example to develop the asymptotic framework. We show how the discrete Wiener–Hopf formulation can be transformed into a singularly perturbed ordinary differential equation and demonstrate that the corresponding continuous diffraction problem emerges as its inner solution. The resulting asymptotic analysis leads to explicit relations between lattice and continuum solutions and provides a uniform asymptotic for the wave field. In Section~\ref{sec:3}, we extend the approach to the case of diffraction by a finite strip. Both the continuous and discrete formulations are reduced to matrix ordinary differential equations using the spectral equation method, and the continuum limit is obtained through an asymptotic analysis of the resulting matrix problem. Numerical results validating the spectral equation approach are also presented. In Section~\ref{sec: diff_series}, we discuss an alternative viewpoint based on diffraction series expansions and show how it leads to the same continuum-limit interpretation. Section~\ref{sec: future_research} outlines possible directions for future research, including applications to more general lattice geometries, polygonal scatterers, and numerical methods based on canonical discrete diffraction problems. Concluding remarks are provided in Section~\ref{sec:concl}.

\section{Asymptotic theory for the Dirichlet half-plane problem}
\label{sec:2}

\subsection{The continuous problem}
\begin{figure}
    \centering
    \includegraphics[width=0.9\linewidth]{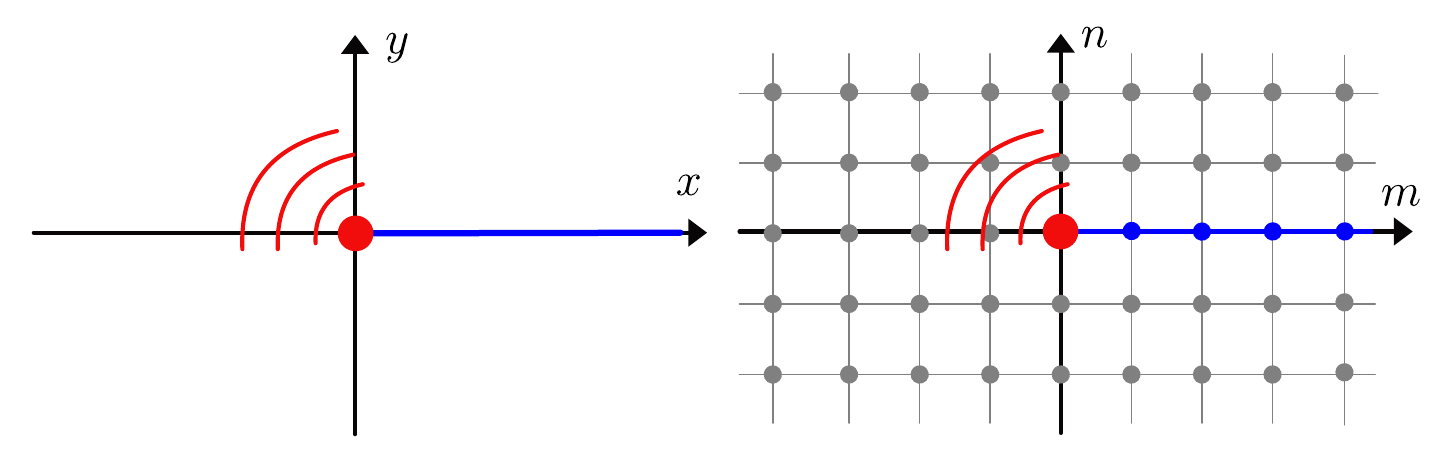}
    \caption{Geometry of the half-plane problem}
    \label{fig:half_plane}
\end{figure}

Let us consider a problem of diffraction by a half-plane with Dirichlet boundary conditions on the surface. The geometry of the problem is shown in Figure~\ref{fig:half_plane}, left.

The total wave field $v$ is assumed to satisfy the inhomogeneous Helmholtz equation:
\begin{equation}
\label{eq:Helm_cont_inhom}
\Delta v(x,y) + k^2 v(x,y) = \sqrt{\frac{\pi}{\epsilon}}\delta(x-\epsilon,y),
\end{equation}
where the limit as $\epsilon\to 0$ is considered. The existence of such a limit is studied in details in \cite{craster2003embedding}. Such a function $v$ is generallly referred to as the edge Green's function. Assume further that $v$ satisfy the Dirichlet boundary condition on the surface of the scatterer:
\[
v(x,0) = 0, \quad x>0,
\]
the radiation condition, and a singular behaviour condition in the vicinity of the edge:
\begin{equation}
\label{eq:edge_condition}
v(x,y) = -\frac{1}{\sqrt{\pi}}r^{-1/2}\sin\left(\frac{\varphi}{2}\right) + O\left(r^{1/2}\right), \text{ as } r\to 0.
\end{equation}
Here $x = r\cos(\varphi)$, $y = r\sin(\varphi)$ are polar coordinates.   
Standard considerations (see, for example, \cite{Korolkov2025}) show that this problem can be reduced to the following Wiener--Hopf problem on the real line:
\begin{equation}
V_-(\xi) =\frac{1}{i\gamma(\xi)}V_+(\xi),\quad \gamma(\xi) = \sqrt{k^2-\xi^2},     
\end{equation}
where 
\begin{equation}
V_-(\xi) = \int_{-\infty}^0 v(x,0) \exp\{i\xi x\}dx,\quad   V_+(\xi) = \int_0^{\infty} \frac{\ptl v}{\ptl y}(x,0^+) \exp\{i\xi x\}dx
\end{equation}
are functions of $\xi$ analytic in the lower and upper half-planes correspondingly.
The solution of this problem that satisfies the growth condition (\ref{eq:edge_condition}) is
\begin{equation}
\label{eq:half_plane_Vpm_cont}
V_-(\xi) = -\frac{1}{\sqrt{k-\xi}},\quad V_+(\xi) = {-i\sqrt{k+\xi}}.
\end{equation}
Note that the field $v(x,y)$ can be reconstructed by means of Green's reconstruction formula, which expresses the solution as an integral involving the spectral function $V_{+}(\xi)$:
\begin{equation}
 v(x,y) = \frac{1}{2\pi i}\int_{-\infty}^\infty\frac{V_+(\xi)}{\gamma(\xi)}\exp\{-i\xi x + i\gamma(\xi)y\}d\xi.
\label{eq:field_rec_half_plane}
\end{equation}
One can easily construct a linear ordinary differential equation (ODE) with meromorphic coefficients for $V_+(\xi)$ (or for $V_-(\xi)$):
\begin{equation}
\label{ODE_c}
\frac{d}{d\xi}V_+(\xi) - \frac{1}{2(k+\xi)}V_+(\xi) = 0.
\end{equation}

A similar equation will be used below for the asymptotic study of lattice problem, and it will be shown that it reduces to (\ref{ODE_c}) as the lattice spacing $h$ tends to zero.

\begin{remark}
It is worth mentioning that the solution of the problem of plane wave diffraction by a half-plane can be reduced to the edge Green's problem considered in the present work via the embedding formula \cite{craster2003embedding}. Indeed, denoting the scattered field for plane wave problem as $u^{\rm sc}(x,y)$ and introducing the spectral function
\[
\Psi_+(\xi) = \int_0^\infty \frac{\ptl u^{\rm sc}}{\ptl y}(x,0^+)\exp\{i\xi x\}dx, 
\]
then, it can be shown that  
\[
\Psi_+(\xi) = -\frac{iV_+(\xi)V_+(-k\cos\theta^{\rm in})}{\xi-k\cos\theta^{\rm in}},
\]
where $\theta^{\rm in}$ is the angle of incidence of the plane wave:
\begin{equation}
\label{eq:plane_wave}
u^{\rm in} = \exp\{i k x\cos{\theta^{\rm in}}+ i k y\sin{\theta^{\rm in}}\}.    
\end{equation}

Once $\Psi_+(\xi)$ is determined the scattered field can be determined everywhere via the inverse Fourier transform and Green's reconstruction formula.
\end{remark}

\subsection{The lattice problem}
Consider a lattice problem for the edge Green's function on a square grid $(m,n)\in \mathbb{Z}^2$, as shown in Figure~\ref{fig:half_plane}, right. The total field is assumed to satisfy the lattice Helmholtz equation
\begin{equation}
\label{eq:Helm_lattice}
\Delta_{(m,n)}[u] + \lk^2u(m,n) = 0,
\end{equation}
everywhere except for the half-plane,
and a homogeneous Dirichlet boundary condition is imposed on the half-plane except from its edge, where a point source is located. This can be summarised by:
\begin{equation}
\label{eq:source_discr_half_plane}
u(m,0) = \varkappa\delta_{m,0}, \quad m\geq0,
\end{equation}
where $\delta_{m,n}$ is the usual Kronecker delta, and the constant source strength $\varkappa$ will be determined later from matching with the continuous problem. Here
\begin{equation}
\label{eq:5_point_stencil}
\Delta_{(m,n)}[u] = u(m,n+1) + u(m,n-1)+u(m+1,n)+ u(m-1,n) -4u(m,n),
\end{equation}
and $\lk = kh$ is a wavenumber scaled by the width of the grid.
Additionally it is required for the field to satisfy the radiation condition which is imposed by using the limiting absorption principle by introducing a small positive imaginary part in the wavenumber $\lk$. In the result the total field should be exponentially decaying at infinity.  

As shown for example in \cite{Korolkov2025}, standard considerations show  that the problem can be reduced to the following Wiener--Hopf problem on the unit circle: 
\begin{equation}
\label{eq:Sol_d}
U_-(s) =\frac{1}{\Upsilon(s)}U_+(s), \quad \Upsilon(s) =(2s)^{-1}\sqrt{(s-\eta_{\rm i1})(s-\eta_{\rm i2})(s-\eta_{\rm o1})(s-\eta_{\rm o2})}.   
\end{equation}
where
\begin{equation}
\label{eq:Upm_half_plane_lattice}
U_-(s) = \sum_{m=-\infty}^{0}s^{m}u(m,0), \quad U_+(s) = \sum_{m=0}^{\infty}s^{m}\ptl_{(m,0)}[u], 
\end{equation}
\[
\eta_{\rm i1} = -\frac{d_1}{2} + \frac{i\sqrt{4-d_1^2}}{2}, \quad \eta_{\rm o1}  = -\frac{d_1}{2} -\frac{i\sqrt{4-d_1^2}}{2}, \quad d_1 = \lk^2 - 2, 
\]
\[
\eta_{\rm i2} = -\frac{d_2}{2} - \frac{\sqrt{d_2^2-4}}{2}, \quad \eta_{\rm o2}  = -\frac{d_2}{2} +\frac{\sqrt{d_2^2-4}}{2}, \quad d_2 = \lk^2 - 6, 
\]
i.e.\ the coefficients $\eta_{{\rm i}j},\eta_{{\rm o}j}$ are functions of the parameter $h$, as well as $U^\pm(s)$ and this dependence will be invoked when appropriate. Moreover, we have defined 
\[
\ptl_{(m,0)}[v] =  u(m,n+1) +\frac{1}{2}\left(u(m+1,n)+ u(m-1,n) +(\lk^2-4)u(m,n)\right)
\]
as a discrete analogue of the normal derivative (see \cite{Korolkov2026} for details). Functions $U_+(s)$ and $U_-(s)$ are analytic function of variable $s$ inside and outside the unit circle, respectively. 

It follows from (\ref{eq:source_discr_half_plane}) and (\ref{eq:Upm_half_plane_lattice}) that 
\begin{equation}
\label{eq:gr_cond_discr}
U_-(s) \to \varkappa, \text{ as } s\to\infty.
\end{equation}
Similarly to the continuous problem, the solution of this problem is as follows: 
\begin{equation}
\label{eq:Sol_Up_discr}
U_-(s) = \frac{s\varkappa}{\sqrt{(s-\eta_{\rm i1})(s-\eta_{\rm i2})}},\quad  U_+(s) = \frac{\varkappa}{2}\sqrt{(s-\eta_{\rm o1})(s-\eta_{\rm o2})}.
\end{equation}
As in the continuous case, the field $u_{m,n}$ can be reconstructed from the spectral function $U_+$ via Green's reconstruction formula, see \eqref{eq:field_integral}.

It can be checked directly that the function $U^+(s)$ satisfies the following ODE:
\begin{equation}
\label{ODE_d}
\frac{d}{ds}U_+(s) - \left(\frac{1}{2(s-\eta_{\rm o1}(h))} +   \frac{1}{2(s-\eta_{\rm o2}(h))}\right)U_+(s)=0.
\end{equation}
\begin{remark}
As in the continuous case, the concept of embedding formula \cite{Korolkov2026} allows one to establish a link between  the edge Green's function problem considered presently and the problem with an incident plane wave. Indeed, denoting the scattered field for the plane wave problem as $u^{\rm sc}(m,n)$, and introduce the spectral function:
\[
\Phi_+(s) = \sum_{m=0}^{\infty}s^{m}\ptl_{(m,0)}[u^{\rm sc}], 
\]
then, it can be shown that $\Phi_+(s)$ can be expressed in terms of $U_+$ as follows:
\[
\Phi_+(s) = -2\frac{\sqrt{\eta_{\rm o1}\eta_{\rm o2}}}{\varkappa^2}\frac{U_+(s)U_+(1/s^{\rm in})}{1-(s/s^{\rm in})}. 
\]
Here $s^{\rm in}$ is the plane wave incidence parameter:
\begin{equation}
\label{eq:plane_wave_discr}
u^{\rm in} = (s^{\rm in})^{m}(q^{\rm in})^n,
\end{equation}
where $q^{\rm in}$ and $s^{\rm in}$ are solutions to the dispersion relation:
\begin{equation}
\label{eq: disp_rel_discr}
s + s^{-1} + q + q^{-1} + \lk^2-4=0.
\end{equation}
The field is then recovered everywhere  via inverse $Z$-transform, and a discrete analogue of Green's reconstruction formula.
\end{remark}

\subsection{Asymptotic analysis}
Our aim is to study the function $U_+(s)$, as $h\to 0$. Indeed, from the discretization procedure we inherit the natural parametrization: 
\begin{equation}
\label{eq:var_change}
\xi = \frac{\log(s)}{ih}.    
\end{equation}
Here, we use the same notation for the spectral variable as in the continuous problem for notational convenience. However, the two variables are not formally equivalent.

Substituting the latter into (\ref{ODE_d}) we obtain a singularly perturbed ODE:
\begin{equation}
\label{eq:ODE_sing}
\frac{1}{ih\exp\{i\xi h\}}\frac{d}{d\xi} U_+^i(\xi) - \left(\frac{1}{2(\exp\{i\xi h\}-\eta_{\rm i1}(h))} +   \frac{1}{2(\exp\{i\xi h\}-\eta_{\rm i2}(h))}\right)U_+^i(\xi)=0,
\end{equation}
where $U_+^i(\xi) = U_+(\exp\{i\xi h\})$. Note that one of the terms in the ODE becomes singular as $h\to 0$. 

Now, let us look for the solution as $h\to 0$ in terms of the series:
\[
U_+^i(\xi) =  U_+^{i0}(\xi) + hU_+^{i1}(\xi)  + ..., 
\]
and restrict our attention only to the leading order term, which we will refer to $\hat U_+^{i0}$ as  the {\it inner solution}. Substituting the series in the equation (\ref{eq:ODE_sing}), expanding the exponentials and $\eta_{ij}$, $\eta_{oj}$ in terms of $h$,  and retaining only the leading order terms we obtain:
\begin{equation}
\frac{d}{d\xi} U_+^{i0}(\xi) - \frac{1}{2(k+\xi)}U^{i0}_+(\xi) = 0,    
\end{equation}
which coincides with the ODE  (\ref{ODE_c}) for the continuous problem. The solution to the latter is given by 
\[ 
U^{i0}_+(\xi)=c\sqrt{k+\xi}, 
\] 
where the constant $c$ is determined by matching with the continuous solution \eqref{eq:half_plane_Vpm_cont}:
\[
c = -i.
\]
Now, let us introduce the scaled coordinate $\zeta = \xi h$, and  the function $U_+^o(\zeta) = U_+(\exp{i\zeta})$. Similarly to what was done before we look for the solutions as $h\to 0$ in terms of the series:
\[
U_+^o(\zeta) =  U_+^{o0}(\zeta) + hU_+^{o1}(\zeta)  + ..., 
\]
the leading order of which, $U_+^{o0}(\zeta)$ being called the outer solution.
Substituting the latter in the equation (\ref{eq:ODE_sing}), and retaining the leading order terms we obtain
\begin{equation}
\label{eq:half_plane_outer}
\frac{1}{i\exp\{i\zeta\}}\frac{d}{d\zeta} U_+^{o0}(\zeta) - \left(\frac{1}{2(\exp\{i\zeta\}-\eta_{\rm o2}(0))} +   \frac{1}{2(\exp\{i\zeta\}-1)}\right) U_+^{o0}(\zeta)=0,
\end{equation}
which coincides with \eqref{ODE_d} for $h=0$, i.e.\ it corresponds to the problem associated with the discrete Laplace equation.
The solution of the latter that satisfies the growth condition (\ref{eq:gr_cond_discr}) at infinity has the following form:
\[
U_+^{o0}(\zeta) = \frac{\varkappa}{2}{\sqrt{(\exp\{i\zeta\}-1)(\exp\{i\zeta\}-\eta_{\rm o2}(0))}}, \quad \eta_{\rm o2}(0) = 3 + 2\sqrt{2}.
\]
To match the inner and outer asymptotic solutions, we employ the Van Dyke matching principle, which states that the outer expansion of the inner solution must coincide with the inner expansion of the outer solution: 
\[
\left(U_+^{i0}(\xi)\right)^o = \left(U_+^{o0}(\zeta)\right)^i, 
\]
where $(\cdot)^o$ and $(\cdot)^i$ denote the outer and inner expansions of a function, respectively, obtained by expressing the function in the outer and inner variables and expanding it in the matching region.
Applying this matching condition yields the following expression for $\varkappa$: 
\begin{equation}
\label{eq:kappa}
\varkappa = -\frac{2}{\sqrt{i(2 + 2\sqrt{2})h}}.
\end{equation}

The same result, of course, can be directly derived from the exact solution (\ref{eq:Sol_Up_discr}), however the procedure based on the asymptotic solution of the differential equation can be generalized to more complicated cases where the exact solution is unknown, as for the problem of diffraction by a strip that is studied later.

\subsection{The limit for the fields}
\begin{figure}
    \centering
    \includegraphics[width=0.9\linewidth]{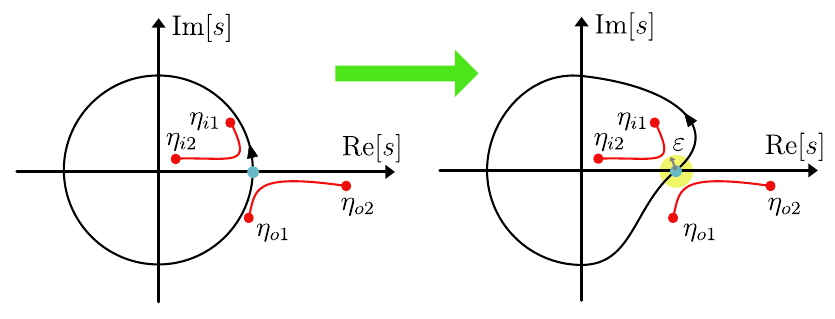}
    \caption{Contour $\sigma$ and the corresponding saddle contour}
    \label{fig:sigma_contours}
\end{figure}

Using the inverse $Z$-transform and Green's reconstruction formula one can recover the total field on the whole lattice:
\begin{equation}
\label{eq:field_integral}
u(m,n) = \frac{1}{2\pi i}\int_{\sigma}\frac{s^mq^n}{s(q-q^{-1})}U_+(s^{-1})ds,
\end{equation}
where $\sigma$ is the unit circle as shown in Figure~\ref{fig:sigma_contours}, left. Direct check shows that the contour of integration passes through a single saddle point that tends to $1$ as $h$ tends to zero. Since $ds/s(q-q^{-1})$ is an Abelian differential of the first kind \cite{Shanin2020}, and $U_+(s^{-1})$ defines a single-valued function on the Riemann surface associated with the dispersion relation \eqref{eq: disp_rel_discr}, the integral \eqref{eq:field_integral} can be evaluated using the method of steepest descent.  Detailed study \cite{Shanin2020} shows that there are only one saddle point $s_*$ that provides exponentially non-small contribution to the integral, and it tends to $1$ as $h\to0$. Thus, in the vicinity of the saddle point the contour of integration can be deformed in such a way that it is exponentially small  almost everywhere except  as sketched in Figure~\ref{fig:sigma_contours}, right.
After the deformation all exponentially non-small contribution happens in the vicinity of the saddle point, and thus
\[
u(m,n) = \frac{1}{2\pi i}\int\limits^{s_*+\varepsilon\exp\{i\alpha\}}_{s_*-\varepsilon\exp\{i\alpha\}}\frac{s^mq^n}{s(q-q^{-1})}U_+(s^{-1})ds  + \rm{e.s.t.},
\]
where e.s.t. stands for exponentially small terms as $\sqrt{m^2+n^2} \to \infty$. Here $\varepsilon$ is a small parameter of order $h/\sqrt{m^2+n^2}$, and 
\[
\alpha = \frac{1}{2}\left(\pi - {\rm arg}\left[\frac{d^2\phi}{ds^2}(s_*)\right]\right), \quad \phi(s) = m\log(s) +  n\log(q). 
\]
In the vicinity of $1$ the spectral function $U_+(s^{-1})$ can be replaced with the inner solution, and after some computations (and using the substitution (\ref{eq:var_change})) we get:
\begin{equation}
\label{eq:Field_limit}
u(m,n) = v(x,y) + O(h),  
\end{equation}
where $x = mh,\quad y=nh$. Thus, we can conclude that the accuracy of the lattice approximation is of order $h$.

Note that the inner asymptotic series is not uniform, and starts to fail as ${\xi}h~\sim 1$. Thus for sufficiently small $(m,n)$ the accuracy of $(\ref{eq:Field_limit})$ starts to deteriorate. Direct check shows that an error term of order $\sqrt{h}$ is added to the result.

A natural way to resolve this issue is to use a composite series 
\begin{equation}
\label{eq:unif_as_half_plane_xi_a}
U_+(s) = U_+^{i0}(\xi) + U_+^{o0}(\zeta) - (U_+^{o}(\zeta))_i + O(h),
\end{equation}
which is uniform for all values of $\xi$, and thus will provide a uniform asymptotic result for all values $(m,n)$:
\begin{equation}
\label{eq:unif_as_half_plane_xi_b}
u_{m,n} = v(x,y) + r(x,y) + O(h),    
\end{equation}
where the residual term $r(x,y)$ is given by
\[
r(x,y) =-\frac{1}{2\pi i}\int_{\sigma}\frac{s^mq^n}{s(q-q^{-1})}\left[U_+^{o0}(-\zeta)-(U_+^{o0})_i(-\zeta)\right]ds.
\]
\begin{remark}
Let us get an estimate  for the free space Green's function, i.e.\ a limiting solution of the equation
\[
\Delta_{(m,n)}[g] + \lk^2 g(m,n)=\delta_{m,0}\delta_{n,0},
\]
satisfied on the entire grid $(m,n)$. Direct computation shows that that the solution satisfying the radiation condition can be represented as\cite{Shanin2020}
\[
g(m,n) = \frac{1}{2\pi i }\int_{\sigma}\frac{s^m q^n}{s(q-q^{-1})}ds.
\]
Similarly to (\ref{eq:Field_limit}),  we obtain
\begin{equation}
\label{eq:Greens_limit}
g(m,n) = -\frac{i}{4}H^{(1)}_0(kr) + O(h^2),
\end{equation}
where $H^{(1)}_0(kr)$ is the zeroth order Hankel function of the first kind, and $r =\sqrt{(mh)^2 + (nh)^2}$. The first term on the right hand side gives the Green's function of the continuous problem. Thus, we have from \eqref{eq:Greens_limit} that on an infinite grid the accuracy of approximation is of order $h^2$, which is consistent with the well-known fact that \eqref{eq:5_point_stencil} is a second order approximation of the Laplace operator.

The estimates \eqref{eq:Field_limit} and \eqref{eq:Greens_limit} exhibit accuracies of order $O(h)$ and $O(h^2)$, respectively. This suggests  that discrete behaviour manifests itself primarily in wave scattering by the boundary, while its influence on wave propagation within the domain is much less pronounced.

\end{remark}

\section{Asymptotic theory for the Dirichlet strip}
\label{sec:3}

\subsection{The continuous problem}

\subsubsection{Problem statement}
\begin{figure}
    \centering
    \includegraphics[width=0.9\linewidth]{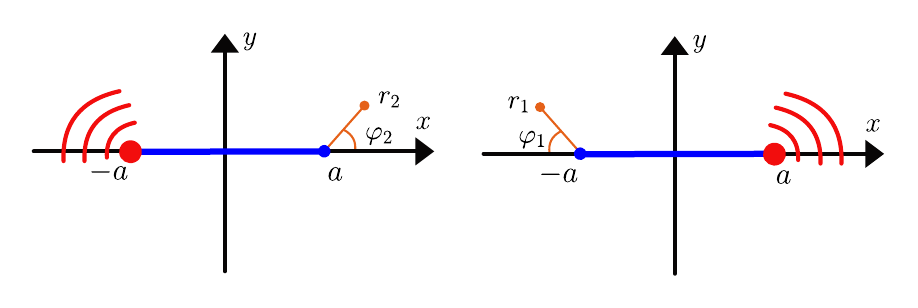}
    \caption{Geometry of  edge Green's function problems for a strip}
    \label{fig:strip_cont}
\end{figure}

Let us consider two edge Green's functions of a strip of length $2a$, with a point sources at the left and right vertices correspondingly, as shown in Figure~\ref{fig:strip_cont}. Let the field $v^j$, $j=1,2$ satisfy the inhomogeneous Helmholtz equation 
\[
\Delta v^j(x,y) + k^2 v^j(x,y) = \sqrt{\frac{\pi}{\epsilon}}\delta(x+(-1)^j(a-\epsilon),y),
\]
where the limit $\epsilon\to 0$ is considered. Assume that $v$ satisfy the Dirichlet boundary condition:
\[
v^j(x,0) = 0, \quad x\in (-a,a).
\]
Additionally, radiation  condition and a singular behaviour condition in the vicinity of the source should be satisfied: 
\begin{equation}
\label{eq:Meixner_strip}
v^j(x,0) = -\frac{1}{\sqrt{\pi}} r_j^{-1/2}\sin\left(\frac{\varphi_j}{2}\right) + O\left(r_j^{1/2}\right),
\end{equation}
where $r_j,\varphi_j$ are local polar coordinates systems in the vicinity of vertices.

\subsubsection{The functional problems}
Standard considerations \cite{Shanin2003} reduce the problems  to the following functional equations:
\begin{equation}
\label{eq:strip_eq}
V^j_+(\xi) + V^j_0(\xi) + V^j_-(\xi)=0,    
\end{equation}
where 
\[
V^j_0(\xi) = \frac{1}{i\gamma(\xi)}\int_{-a}^{a}\exp\{i\xi x\}\frac{\ptl v^j}{\ptl y}(x,0^+)dx,
\]
\[
V^j_-(\xi) = \int_{-\infty}^{-a}\exp\{i\xi x\}v^j(x,0)dx,
\]
\[
V^j_+(\xi) = \int_{a}^{\infty}\exp\{i\xi x\}v^j(x,0)dx.
\]
The growth conditions follow from \eqref{eq:Meixner_strip}. In the lower half-plane, as $\xi \to \infty$ we have
\begin{align}
V^1_- \sim \xi^{-1/2}\exp\{-i\xi a\},\quad V^1_0 \sim \xi^{-3/2}\exp\{i\xi a\},\\
V^2_- \sim \xi^{-3/2}\exp\{-i\xi a\},\quad V^2_0 \sim \xi^{-1/2}\exp\{i\xi a\}.
\end{align}
In the upper half-plane, as $\xi \to \infty$ we have
\begin{align}
V^1_+ \sim \xi^{-3/2}\exp\{i\xi a\},\quad V^1_0 \sim \xi^{-1/2}\exp\{-i\xi a\},\\
V^2_+ \sim \xi^{-1/2}\exp\{i\xi a\},\quad V^1_0 \sim \xi^{-3/2}\exp\{-i\xi a\}.
\end{align}
The functions $V^j_+(\xi)$ are analytic in the lower and upper half-planes correspondingly, and 
\[
\tilde V^j_0(\xi) \equiv i\gamma(\xi)V^j_0(\xi)
\] 
is an entire function.

\subsubsection{The embedding formula}
The solution of the problem of diffraction by a plane wave can be recovered via the embedding formula \cite{craster2003embedding,Biggs2006,Shanin2003}. Denote the scattered field for the plane wave problem as $u^{sc}$ and introduce the spectral function
\[
\tilde\Psi_0(\xi) = \int_{-a}^a\exp\{i\xi x\}\frac{\ptl u^{\rm sc}}{\ptl y}(x,0^+)dx,
\]
Then, embedding formula states that
\[
\tilde\Psi_0(\xi) = \frac{\tilde V^2_0(\xi)\tilde V^1_0(-k\cos\theta^{\rm in})-\tilde V^1_0(\xi)\tilde V^2_0(-k\cos\theta^{\rm in})}{\xi-k\cos\theta^{\rm in}},
\]
where $\theta^{\rm in}$ is the angle of incidence (\ref{eq:plane_wave}).
The field can be reconstructed from  $\tilde\Psi_0(\xi)$ by means of Green's reconstruction formula similar to (\ref{eq:field_rec_half_plane}).

\subsubsection{The spectral equation}
The functional problems \eqref{eq:strip_eq} can be reduced to a matrix ordinary differential equation with rational coefficients, known as spectral equation. The method relies on the study of certain Wronskians, i.e.\ determinants formed from the unknown functions and their first derivatives. This approach was originally introduced in \cite{Shanin2003}, and we therefore present only the resulting equations. Nevertheless, in Section~\ref{sec:Matrix_ODE_lattice}, we will adapt the method to derive the spectral equation corresponding to the lattice problem.

The unknown functions satisfy the following equation:
\begin{equation}
\label{eq:matrix_ODE}
\frac{d}{d\xi}{\rm V}_n(\xi) = \rmK_c(\xi){\rm V}_n(\xi), 
\end{equation}
where
\[
\rmK_c(\xi)=\left[ia\begin{pmatrix}
 -1 & 0\\
 0 & 1 
\end{pmatrix} + \frac{{\rmK}^+}{\xi - k}+ \frac{{\rmK}^-}{\xi + k}\right], \quad
{\rm V}_n(\xi) = 
\begin{pmatrix}
V_n^1(\xi) \\
V_n^2(\xi)
\end{pmatrix},
\]
and $n\in \{0,-,+\}$. The matrices ${\rmK}^+$ and ${\rmK}^-$ are unknown, of size $2\times 2$,  and do not depend on $\xi$:
\[
{\rmK}^\pm = 
\begin{pmatrix}
 K^{\pm}_{11} & K^{\pm}_{12}\\
 K^{\pm}_{21} & K^{\pm}_{22}
\end{pmatrix}.
\]

The symmetry $\xi\to-\xi$ follows from the symmetry $x\to-x$. Indeed, 
\[
v^1(x) = v^2(-x) \implies   \begin{pmatrix}
V_n^1(\xi) \\
V_n^2(\xi)
\end{pmatrix} =  \begin{pmatrix}
V_n^2(-\xi) \\
V_n^1(-\xi)
\end{pmatrix}.
\]
Thus: 
\[
K^+_{11} = K^+_{22},\quad K^-_{12} = K^+_{21},\quad K^-_{21} = K^+_{12},\quad K^-_{22} = K^+_{11}. 
\]
Moreover, it follows from the same symmetry that
\begin{equation}
\label{eq:V0symmetry}
\begin{pmatrix}
V_0^1(0) \\
V_0^2(0)
\end{pmatrix} = 
A_c\begin{pmatrix}
1 \\
1
\end{pmatrix},
\end{equation}
for some unknown constant $A$. 

The equation~\eqref{eq:matrix_ODE} is a matrix Fuchsian equation with two regular singular points at $\xi=\pm k$, and one irregular singular point at infinity, i.e.\ it can be reduced to a scalar confluent Heun equation \cite{Ronveaux1995,SlavyanovLay2000}.

The regular singular points \(\pm k\) both have characteristic exponents \(0\) and \(-1/2\). These exponents correspond to the eigenvalues of the matrices \(\rmK^{-}\) and \(\rmK^{+}\). The general representation of \(\rmK^{+}\) is 
\[
{\rmK}^+ = \rmB
\begin{pmatrix}
-1/2 & 0\\
0 & 0
\end{pmatrix}
\rmB^{-1},
\quad
\rmB = 
\begin{pmatrix}
1 & \alpha_2\\
\alpha_1 & 1
\end{pmatrix},
\]
where $\alpha_j$  are unknown parameters that are determined from the global restrictions that are introduced below.


\subsubsection{The global restrictions}
It follows from the classical theory of ordinary differential equations~\cite{Olver2014,Nayfeh2000} that, in a neighbourhood of each singular point, there exists a pair of linearly independent fundamental solutions that can be represented by Frobenius series.

In the vicinity of $k$ we have the following solutions:
\[
\rmZ_1(\xi) = \frac{1}{\sqrt{k-\xi}}\begin{pmatrix}
    \alpha_2\\
    1
\end{pmatrix} + O((k-\xi)^{1/2}),\quad \rmZ_2(\xi) = \begin{pmatrix}
    1\\
    \alpha_1
\end{pmatrix} + O(k - \xi).
\]

Similarly, in the vicinity of $-k$ we have:
\[
\rmY_1(\xi) = \frac{1}{\sqrt{k+\xi}}\begin{pmatrix}
   1\\
    \alpha_2
\end{pmatrix} + O((k+\xi)^{1/2}),\quad \rmY_2(\xi) = \begin{pmatrix}
    \alpha_1\\
    1
\end{pmatrix} + O(k+\xi).
\]
Solutions satisfying the prescribed growth conditions at infinity exhibit the following asymptotic behaviour:
\[
\rmW_1(\xi) = \exp\{-ia\xi\}
\begin{pmatrix}
 -(i\xi)^{-1/2}\\
 0
\end{pmatrix} + O(\xi^{-3/2}),
\]
\[
\rmW_2(\xi) = \exp\{ia\xi\}
\begin{pmatrix}
 0\\
 -(-i\xi)^{-1/2}
\end{pmatrix} + O(\xi^{-3/2}).
\]
Let us take the regular point $\xi=0$ as a starting point for the solution of the equation. 
Consider a pair of fundamental solutions $\rmE_1(\xi),\ \rmE_2(\xi)$ normalized such that:
\begin{equation}
\label{eq:start_cond}
\rmE_1(0) = 
\begin{pmatrix}
1 \\
0
\end{pmatrix}, \quad 
\rmE_2(0) = 
\begin{pmatrix}
0 \\
1
\end{pmatrix}.
\end{equation}
\begin{figure}
    \centering
    \includegraphics[width=0.65\linewidth]{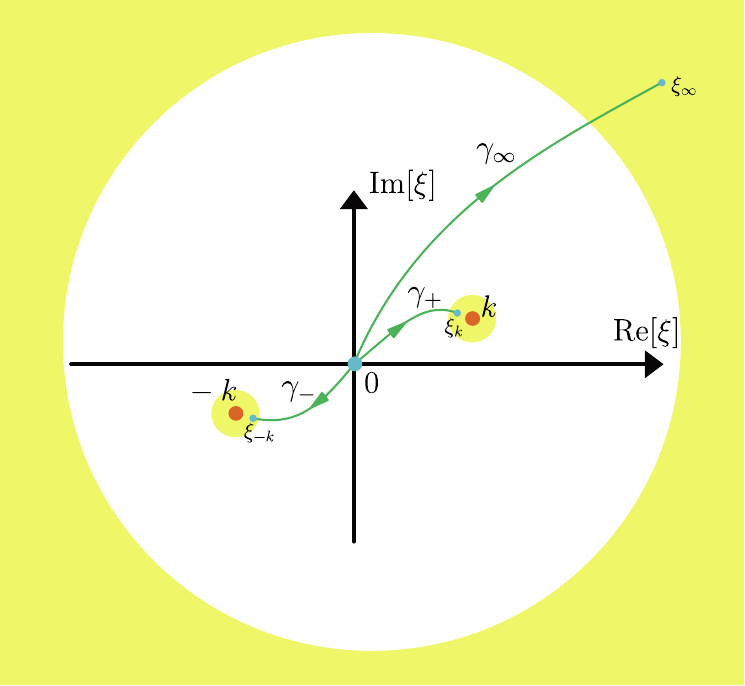}
    \caption{Contours used in the solution of the spectral equation (\ref{eq:matrix_ODE})}
    \label{fig:ODE_contours}
\end{figure}
Solving \eqref{eq:matrix_ODE} with the initial conditions \eqref{eq:start_cond} along the contours $\gamma_-$, $\gamma_+$, and $\gamma_\infty$ shown in Figure~\ref{fig:ODE_contours}, we obtain connection relations between the analytic continuations of the solutions $\rmE_j(\xi)$ and the fundamental solutions defined in neighbourhoods of the corresponding singular points:
\begin{align}
(\rmE_1(\xi_k),\rmE_2(\xi_k)) = (\rmZ_1(\xi_k),\rmZ_2(\xi_k))\rmM^+,\\ 
(\rmE_1(\xi_{-k}),\rmE_2(\xi_{-k})) = (\rmY_1(\xi_{-k}),\rmY_2(\xi_{-k}))\rmM^-,\\
(\rmE_1(\xi_\infty),\rmE_2(\xi_\infty)) = (\rmW_1(\xi_\infty),\rmW_2(\xi_\infty))\rmM^\infty.   
\end{align}
Here, $\rmM^\pm$ and $\rmM^\infty$ are the corresponding connection matrices, which depend only on the parameters $\alpha_j$. The points $\xi_{\pm k}$ are chosen in sufficiently small neighbourhoods of $\pm k$, respectively, while $\xi_\infty$ lies in a neighbourhood of infinity. The notation $(\cdot,\cdot)$ denotes the matrix obtained by concatenating the two column vectors.

Introduce also a  matrix $\rmM^{+,\infty}$ that connects solutions in the vicinity of $k$ and $\infty$:
\[
(\rmZ_1(\xi_\infty),\rmZ_2(\xi_\infty)) = (\rmW_1(\xi_\infty),\rmW_2(\xi_\infty))\rmM^{+,\infty}.
\]

Obviously:
\[
\rmM^{+,\infty} = {\rmM}^{\infty}(\rmM^+)^{-1}.
\]

A convenient framework for working with connection matrices is provided by the ordered exponential (OE) notation \cite{Shanin2015a}. We recall the definition in Appendix~\ref{app:OE}. Using OE notation one can express connection matrices as follows:
\begin{align}
\label{eq:OE_con_Mat_a}
\rmM^\pm &= (\rmZ_1(\xi_{\pm k}),\rmZ_2(\xi_{\pm k}))^{-1}\rmOE\left[\int_{\gamma_\pm} \rmK_c(\tau) d\tau\right],
\\
\rmM^\infty &= (\rmW_1(\xi_\infty),\rmW_2(\xi_\infty))^{-1}\rmOE\left[\int_{\gamma_\infty} \rmK_c(\tau) d\tau\right],\\
\rmM^{+,\infty} &= (\rmW_1(\xi_\infty),\rmW_2(\xi_\infty))^{-1}\rmOE\left[\int\limits_{-\gamma_++\gamma_\infty} \rmK_c(\tau) d\tau\right](\rmZ_1(\xi_k),\rmZ_2(\xi_k)),
\end{align}
where  $-\gamma^+$ is the contour $\gamma^+$ passed in the opposite direction.

It was shown in \cite{Shanin2003} that if 
\begin{equation}
\label{eq:gl_restr_cont}
M_{1,2}^{+,\infty} =0, \quad M_{2,1}^+ + M_{2,2}^+ = 0,  
\end{equation}
then solutions of (\ref{eq:matrix_ODE}) turn into $\rmV_\pm(\xi)$ and $\rmV_0(\xi)$. Indeed, take
\[
\rmV(\xi) = \rmW_2(\xi)
\]
as solution of (\ref{eq:matrix_ODE}). The first condition (\ref{eq:gl_restr_cont}) provides the analyticity of $\rmV(\xi)$ in the upper half-plane. A similar result holds in the lower half-plane by  symmetry. Now, let us take 
\[
\rmV(\xi) = \rmV_0(\xi).
\]

It follows from (\ref{eq:V0symmetry}) that 
\[
\rmV(\xi) = A_c\left(\rmE_1(\xi)+\rmE_2(\xi)\right),
\]
and the second condition (\ref{eq:gl_restr_cont}) provides the correct power behaviour in the vicinity of $k$. Again, by  symmetry we will have the correct behaviour in the vicinity of $-k$.

Let us express the value of the constant $A$ in terms of elements of connection matrices. Indeed, $\rmV_0$ can be constructed as
\[
\rmV_0(\xi) = -\rmV_+(\xi) - \rmV_-(\xi) = -\begin{pmatrix}
W_{21}(\xi) + W_{22}(-\xi)\\
W_{22}(\xi) + W_{21}(-\xi)
\end{pmatrix},
\]
where we have introduced
\[
\begin{pmatrix}
W_{21}(\xi)\\
W_{22}(\xi)
\end{pmatrix}\equiv \rmW_2(\xi) .
\]
It follows from the normalization of $\rmE_i$ and the definition of connection matrices that
\[
\rmW_2(0) =
\frac{1}{\det{\rmM^\infty}}
\begin{pmatrix}
-M^\infty_{1,2}\\
M^\infty_{1,1}
\end{pmatrix}.
\]
Thus, by construction 
\begin{equation}
\label{eq:A_const_cont}
A_c = \frac{M^\infty_{1,2}-M^\infty_{1,1}}{\det{\rmM^\infty}}.
\end{equation}

The conditions \eqref{eq:gl_restr_cont} define a nonlinear system of equations for the parameters $\alpha_j$. Once this system has been solved, the corresponding values of $\alpha_j$ can be substituted into the original ordinary differential equation together with the initial condition \eqref{eq:V0symmetry} with \eqref{eq:A_const_cont}. Solving the resulting initial-value problem yields the functions $V_{\pm}^j$ and $V_0^j$.

\subsection{The lattice problem}
\subsubsection{Problem statement}
\begin{figure}
    \centering
    \includegraphics[width=0.9\linewidth]{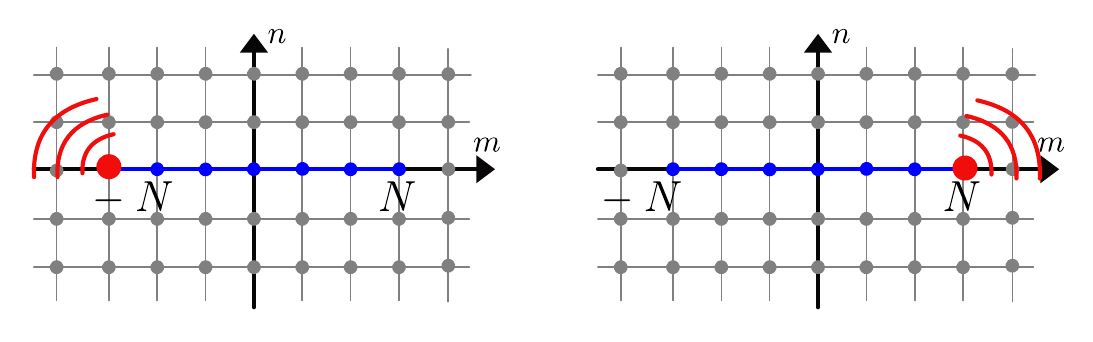}
    \caption{Geometry of edge Green's functions problems for a strip}
    \label{fig:strip_lattice}
\end{figure}

Consider a lattice analogue of  the edge Green's functions. The geometry of the resulting problems is shown in Figure~\ref{fig:strip_lattice}. 
Let the field $u^j(m,n)$ satisfy the lattice Helmholtz equation \eqref{eq:Helm_lattice}
everywhere outside the strip, together with inhomogeneous Dirichlet boundary conditions on the strip:
\begin{equation}
\label{eq:source_amp_lattice}
u^j(m,0) = \varkappa\delta_{m,(-1)^jN},\quad m \in [-N,N],
\end{equation}
where the source amplitude $\varkappa$ will be determined via matching with the continuous problem.
Additionally, the solution should satisfy the radiation condition.
\subsubsection{The functional problems}
Following standard considerations \cite{Korolkov2025}, the problems can be reduced to the following functional equations:
\begin{equation}
\label{eq:func_eq_strip_discr}
U^j_-(s) + U^j_0(s) + U^j_+(s) = 0,
\end{equation}
where
\begin{align}
\label{eq:Upm1}
U^1_-(s) &= \sum_{m=-\infty}^{-N}s^{m}u^1(m,0), \quad U^1_+(s) = \sum_{m=N+1}^{\infty}s^{m}u^1(m,0),\\
\label{eq:Upm2}
U^2_-(s) &= \sum_{m=-\infty}^{-N-1}s^{m}u^2(m,0), \quad U^2_+(s) = \sum_{m=N}^{\infty}s^{m}u^2(m,0),
\end{align}
\begin{equation}
\label{eq:Uj0_strip_lattice}
U^j_0(s) = -(\Upsilon(s))^{-1}\sum_{m=-N}^{N}s^{m}\ptl_{(m,0)}[u^j].
\end{equation}

The growth conditions as \(s\to\infty\) are given by
\begin{align}
U_-^1(s) &= O(s^{-N}), \quad U_0^1(s) = O(s^{N-1}),\\
U^2_-(s) &= O(s^{-N-1}), \quad U_0^2(s) = O(s^{N-1}),
\end{align}
and as $s\to 0$
\begin{align}
U_+^1(s) &= O(s^{N+1}), \quad U_0^1(s) = O(s^{-N+1}),\\
U^2_+(s) &= O(s^{N}), \quad U_0^2(s) = O(s^{-N+1}).
\label{eq:growth_discr}
\end{align}
The functions $U^j_\pm$ are analytic inside and outside the unit circle, and 
\[
\tilde U_0^j(s) \equiv \Upsilon(s)U_0^j(s) 
\]
is a meromorphic function on the whole complex plane.

\subsubsection{The embedding formula}
\label{sec:embedding}
The embedding formula for the discrete problem can be derived in much the same way as its continuous counterpart. However, several technical differences must be taken into account \cite{Korolkov2026}. Furthermore, since such an embedding formula has not previously been derived for the discrete problem, we find it worthwhile to present the derivation in full.

First, let us state a problem for the incident plane wave.  Let the total field be presented as a sum of the incident and scattered field: 
\[
u = u^{\rm in} + u^{\rm sc},
\]
with $u^{\rm in}$ given by (\ref{eq:plane_wave_discr}). 


Standard considerations (see~\cite{Korolkov2025}) lead to a functional equation of the type (\ref{eq:func_eq_strip_discr}):
\begin{equation}
\label{eq:func_strip_eq_discr_in}
\Phi_+(s) + \Phi_0(s) + \Phi_-(s)=0,
\end{equation}
where 
\begin{align}
\label{eq:Phi_min}
\Phi_-(s) &= \sum_{m=-\infty}^{-N-1}s^{m}u^{\rm sc}(m,0) - \frac{(s^{\rm in})^{N}s^{-N}}{1 - s(s^{\rm in})^{-1}},\\
\label{eq:Phi_pl}
\Phi_+(s) &= \sum_{m=N+1}^{\infty}s^{m}u^{\rm sc}(m,0) + \frac{(s^{\rm in})^{-N}s^{N}}{1 - s(s^{\rm in})^{-1}},\\
\label{eq:Phi_zero}
\Phi_0(s) &= -(\Upsilon(s))^{-1}\sum_{m=-N}^{N}s^{m}\ptl_{(m,0)}[u^{\rm sc}].
\end{align}

The difference now is that $\Phi_\pm(s)$ have an additional pole that corresponds to the incident wave.  Define also
\[
\tilde \Phi_0(s) \equiv \Upsilon(s)\Phi_0(s).
\]

In \cite{Korolkov2026} the derivation of the embedding formula was given both using a Wiener--Hopf perspective, and an operator approach. In order not to repeat ourselves, here we will follow the so-called determinant approach (\cite{Shanin2015}). Consider a pair $(\Phi_+(s),\Phi_-(s))$, and present it in the following form:
\[
(\Phi_-(s),\Phi_+(s)) = (r_1(s),r_2(s))
\begin{pmatrix}
U_-^1(s) & U_+^1(s)\\
U_-^2(s) & U_+^2(s)
\end{pmatrix},
\]
where the functions $r_j(s)$ are to be determined, and $U^\pm_j$ are defined by (\ref{eq:Upm1}-\ref{eq:Upm2}). It follows from Cramer's rule that
\[
r_1(s) = \frac{D_1}{D},\quad r_2(s) = \frac{D_2}{D},
\quad 
D = \begin{vmatrix}
U^1_-(s) & U^1_+(s)\\
U^2_-(s) & U^2_+(s)
\end{vmatrix},
\]
\[
D_1 = \begin{vmatrix}
\Phi_-(s) & \Phi_+(s)\\
U^2_-(s) & U^2_+(s)
\end{vmatrix},\quad D_2 = \begin{vmatrix}
U^1_-(s) & U^1_+(s)\\
\Phi_-(s) & \Phi_+(s)
\end{vmatrix},
\]
where $|\cdot|$ denotes the determinant of a matrix. Let us study the determinant $D$ using  the relations (\ref{eq:func_eq_strip_discr}) and (\ref{eq:func_strip_eq_discr_in}), and Liouville theorem. Indeed, $D$ can be expressed in terms of functions that are meromorphic inside and outside the unit circle:
\begin{equation}
\label{eq:D_repres_1}
D = -\frac{1}{\Upsilon(s)}\begin{vmatrix}
U^1_-(s) & \tilde U^1_0(s)\\
U^2_-(s) & \tilde U^2_0(s)
\end{vmatrix} = -\frac{1}{\Upsilon(s)}\begin{vmatrix}
U^1_0(s) & \tilde U^1_+(s)\\
U^2_0(s) & \tilde U^2_+(s)
\end{vmatrix}.
\end{equation}
Studying \(D(s)\) as an analytic function and taking into account the relations \eqref{eq:func_eq_strip_discr}--\eqref{eq:growth_discr}, we find that it possesses branch points at \(\eta_{\rm o1}\), \(\eta_{\rm i1}\), \(\eta_{\rm o2}\), and \(\eta_{\rm i2}\). Furthermore, it behaves as \(s^{-1}\) as \(s\to\infty\) and as \(s\) as \(s\to 0\). Thus,
\begin{equation}
\label{eq:detD_calc}
D(s) = \frac{\chi}{\Upsilon(s)}, \quad  \chi = \frac{1}{\varkappa\ptl_{(-N,0)}[u^1]}.
\end{equation}
where we also took into account the symmetry of the problem $m \to -m$ that leads to a symmetry $s\to 1/s$.
The determinants $D_j(s)$ can be studied in a similar fashion to get:
\begin{equation}
\label{eq:D_repres_2}
D_1(s) = \frac{1}{\Upsilon(s)(1-s(s^{\rm in})^{-1})}R_1,\quad D_2(s) = \frac{1}{\Upsilon(s)(1-s(s^{\rm in})^{-1})}R_2.
\end{equation}
 Using expressions analogous to (\ref{eq:D_repres_1}) for $D_1$ and $D_2$ and computing the residues at $s = s^{\rm in}$ one can obtain
\[
R_1 = - (s^{\rm in})^{-1}\tilde U_0^2(s^{\rm in}), \quad R_2 = (s^{\rm in})^{-1}\tilde U_0^1(s^{\rm in}).
\]

Using the latter, we obtain the embedding formula: 
\[
\tilde \Phi_0(s) = \frac{\tilde U_0^1(s)\tilde U_0^2(s^{\rm in})- \tilde U_0^2(s)\tilde U_0^1(s^{\rm in})}{\chi(s - s^{\rm in})}.
\]
The field can be reconstructed from $\tilde{\Phi}_0$ using Green's reconstruction formula similarly to (\ref{eq:field_integral}).

\subsubsection{The spectral equation}
\label{sec:Matrix_ODE_lattice}
The functional problems \eqref{eq:func_eq_strip_discr} can be reduced to a matrix ordinary differential equation through an analysis of the Wronskians of the unknown functions, following the approach developed in Section~\ref{sec:embedding}.


Consider the equation
\begin{equation}
\label{eq:ODE_lattices}
\frac{d}{ds}\rmU(s) = \rmK_d(s)\rmU(s), \quad \rmU(s) = 
\begin{pmatrix}
U_-^1(s) & U_+^1(s) \\
U_-^2(s) & U_+^2(s)
\end{pmatrix}. 
\end{equation}

The elements of the matrix $\rmK_d(s)$ can be presented as
\[
\{\rmK_d(s)\}_{jk}=\frac{D_{jk}(s)}{D(s)}, 
\]
where  $D(s)$ is given by (\ref{eq:detD_calc}), and
$D_{m,n}$ are obtained by replacing the $j$-th column of $\rmU(s)$ with the derivative of the $k$-th column of $\rmU(s)$. 

Studying $D_{jk}(s)$ similarly to $D(s)$ we obtain
\[
D_{jk}(s) = \frac{P^4_{jk}(s)}{s\Upsilon(s)(s-\eta_{\rm i1})(s-\eta_{\rm i2})(s-\eta_{\rm o1})(s-\eta_{\rm o2})},
\]
where $\rmP^4_{jk}(s)$ are polynomials of 4-th order. To be more precise, it is a polynomial of fourth order for $D_{1,1},D_{1,2},D_{2,2}$ and a polynomial of the third order for $D_{2,1}$:
\begin{equation}
\label{eq:disc_K_gen_form}
\rmK_d(s) = \frac{1}{s(s-\eta_{\rm i1})(s-\eta_{\rm i2})(s-\eta_{\rm o1})(s-\eta_{\rm o2})}
\begin{pmatrix}
P^4_{11}(s)&sP^3_{12}(s)\\
P^3_{21}(s)&P^4_{22}(s)
\end{pmatrix},
\end{equation}
where $P^4_{1,2}(s)\equiv sP^3_{1,2}(s)$, with $P^3_{1,2}(s)$ being a third-order polynomial, while $P^3_{21}(s)\equiv P^4_{21}(s)$ is also a third-order polynomial.
From the symmetry $m\to-m$ follows the symmetry $s\to1/s$. Thus,
\begin{align*}
\{\rmK_d(s)\}_{11} = -s^{-2}\left\{\rmK_d\left(\frac{1}{s}\right)\right\}_{22}, \quad \{\rmK_d(s)\}_{12} = -s^{-2}\left\{\rmK_d\left(\frac{1}{s}\right)\right\}_{21},\\
\{\rmK_d(s)\}_{21} = -s^{-2}\left\{\rmK_d\left(\frac{1}{s}\right)\right\}_{12}, \quad \{\rmK_d(s)\}_{22} = -s^{-2}\left\{\rmK_d\left(\frac{1}{s}\right)\right\}_{11}.
\end{align*}

Let us write $\rmK_d$ in the following form:
\begin{equation}
\label{eq:Kd_mat}
\rmK_d = \frac{\rmG}{s} + \frac{\rmK^{i1}}{s-\eta_{\rm i1}} + \frac{\rmK^{i2}}{s-\eta_{\rm i2}} + \frac{\rmK^{o1}}{s-\eta_{\rm o1}} + \frac{\rmK^{o2}}{s-\eta_{\rm o2}}.
\end{equation}
The matrices $\rmK^{ij}$ can be expressed in terms of the matrices $\rmK^{oj}$ by using  symmetry. For example:
\[
K^{i1}_{11}=K^{o1}_{22}.
\]
The characteristic exponents of the solutions of (\ref{eq:ODE_lattices}) at the singular points are given by the eigenvalues of the corresponding matrices \(\rmK^{ij}\). At $0,\infty$ they are $\pm(-N+1,N)$, and at $\eta_{ij},\eta_{oj}$ they are $-1/2,0$. Thus, taking into account the symmetry relations, $\rmK$ is known up to $6$ constants.
An additional restriction follows from the structure of (\ref{eq:disc_K_gen_form}):
\begin{equation}
\label{eq:G12zero}
G_{12} = 0.    
\end{equation}

Furthermore, analysing the system as $s\to\infty$ and $s\to 0$, we obtain
\begin{equation}
\label{eq:far_field_lattice_ODE}
\rmG + \sum_{j = 1}^2\rmK^{ij} +\sum_{j = 1}^2\rmK^{oj} = 
\begin{pmatrix}
 -N & -G_{21}\\
 0 & N-1\\
\end{pmatrix}.
\end{equation}
 The latter yields three additional constraints on the parameters. However, only one of these is independent, while the other two follow from the characteristic exponents at $0$ and $\infty$.

Let us parametrise the unknown matrices in (\ref{eq:Kd_mat}) as follows:
\begin{align}
\rmK^{i1} &= 
\rmB_1
\begin{pmatrix}
-1/2 & 0\\
 0 & 0
\end{pmatrix}{\rmB_1}^{-1}, 
\quad \rmB_1 = \begin{pmatrix}
 1 & \alpha_2\\
  \alpha_1 & 1
\end{pmatrix},\\
\rmK^{i2} &= 
\rmB_2
\begin{pmatrix}
-1/2 & 0\\
 0 & 0
\end{pmatrix}{\rmB_2}^{-1}, 
\quad \rmB_2 = \begin{pmatrix}
 1 & \alpha_4\\
  \alpha_3 & 1
\end{pmatrix},\\
\rmG &= 
\rmB_3
\begin{pmatrix}
-N+1 & 0\\
 0 & N
\end{pmatrix}{\rmB_3}^{-1}, 
\quad \rmB_3 = \begin{pmatrix}
 1 & 0\\
  g & \varkappa
\end{pmatrix},
\label{eq:G_param}
\end{align}
where parameter $g$ in $\rmB_3$ can be expressed in terms of $\alpha_j$.
\begin{equation}
\label{eq:g_par}
g = \frac{\alpha_1 (\alpha_2 (\alpha_3-\alpha_4)+\alpha_3 \alpha_4-1)-\alpha_2 \alpha_3 \alpha_4+\alpha_2-\alpha_3+\alpha_4}{2(2N-1) (\alpha_1 \alpha_2-1) (\alpha_3 \alpha_4-1)}.
\end{equation}
Then, due to the symmetry $m\to-m$ we have
\[
\rmK^{o1} = 
\rmB'_1
\begin{pmatrix}
-1/2 & 0\\
 0 & 0
\end{pmatrix}{\rmB'_1}^{-1}, 
\quad B'_1 = \begin{pmatrix}
 \alpha_1 & 1\\
  1 & \alpha_2
\end{pmatrix},
\]
\[
\rmK^{o2} = 
B'_2
\begin{pmatrix}
-1/2 & 0\\
 0 & 0
\end{pmatrix}{B'_2}^{-1}, 
\quad B'_2 = \begin{pmatrix}
 \alpha_3 & 1\\
  1 & \alpha_4
\end{pmatrix},
\]
Note that (\ref{eq:G12zero}) is satisfied due to the structure of $\rmB_3$, and (\ref{eq:far_field_lattice_ODE}) holds due to (\ref{eq:g_par}). 

Thus, if  the $4$ parameters $\alpha_1,\ldots,\alpha_4$ are known, then (\ref{eq:ODE_lattices}) can be solved directly. 

One additional restriction follows from the requirement that the solution exhibit no logarithmic behaviour at $0$ (see Appendix~\ref{app:a}).  Finally, $4$ additional relations follow from the global restrictions that are introduced in the next section.  Eventually the problem of determining the parameters $\alpha_j$ is reduced to  a system of $5$ non-linear equations for the $4$ unknown parameters. We do not study the question of the existence of a unique solution for such a system, however it follows indirectly from the problem statement of the corresponding diffraction problem.


Using the symmetry of the problem at $s=1$ the solution at this point has the form:
\begin{equation}
\label{eq:start_cond_discr}
V(1) = A_d
\begin{pmatrix}
1 \\
1
\end{pmatrix}.
\end{equation}
The constant $A_d$ can be determined from the behaviour at infinity, see the next section.

Once the parameters $\alpha_j$ are determined, the equation (\ref{eq:ODE_lattices}) is solved  with initial condition (\ref{eq:start_cond_discr}) and the unknown functions $U^j_\pm(s),\ U^j_0(s)$ are recovered.

It is worth noting that \eqref{eq:ODE_lattices} is a matrix Fuchsian system with six regular singular points. This observation places the problem of diffraction by a discrete strip within the framework of the theory of ordinary differential equations and opens new avenues for its analytical investigation. One such avenue is provided by differential Galois theory \cite{Khovanskii2014}, which offers powerful tools for studying the structure of solutions and their analytic properties.

\subsubsection{The global restrictions}
Similarly to the continuous case, consider a pair of solutions $\rmE_1(s),\rmE_2(s)$  such that
\[
\rmE_1(1) = 
\begin{pmatrix}
1 \\
0
\end{pmatrix}, \quad 
\rmE_2(1) = 
\begin{pmatrix}
0 \\
1
\end{pmatrix}.
\]
In the vicinity of the point $\eta_{\rm i1}$ we introduce a pair of fundamental solutions behaving as
\begin{equation}
\label{eq:Z1_as}
\rmZ^1_1 = \frac{1}{\sqrt{s-\eta_{\rm 1}}}
\begin{pmatrix}
 \alpha_2\\
 1
\end{pmatrix} + O((s-\eta_{\rm i1})^{-1/2}),\quad \rmZ^1_2 = \begin{pmatrix}
 1\\
 \alpha_1
\end{pmatrix} + O(s-\eta_{\rm i1}).
\end{equation}
Similarly, in the vicinity of $\eta_{\rm i2}$ we have
\[
\rmZ^2_1 = \frac{1}{\sqrt{s-\eta_{\rm i2}}}\begin{pmatrix}
 \alpha_4\\
 1
\end{pmatrix} + O((s-\eta_{\rm i2})^{-1/2}),\quad \rmZ^2_2 = \begin{pmatrix}
1\\
 \alpha_3
\end{pmatrix} + O(s-\eta_{\rm i2}).
\]
Finally, near $0$ we have
\begin{equation}
\label{eq:W1_W2_sols}
\rmW_1 = s^{-N+1}\begin{pmatrix}
1\\
 g
\end{pmatrix} + O(s^{-N+2}),\quad \rmW_2 = s^{N}\begin{pmatrix}
0\\
\varkappa
\end{pmatrix} + O(s^{N+1}).
\end{equation}

\begin{figure}
    \centering
    \includegraphics[width=0.8\linewidth]{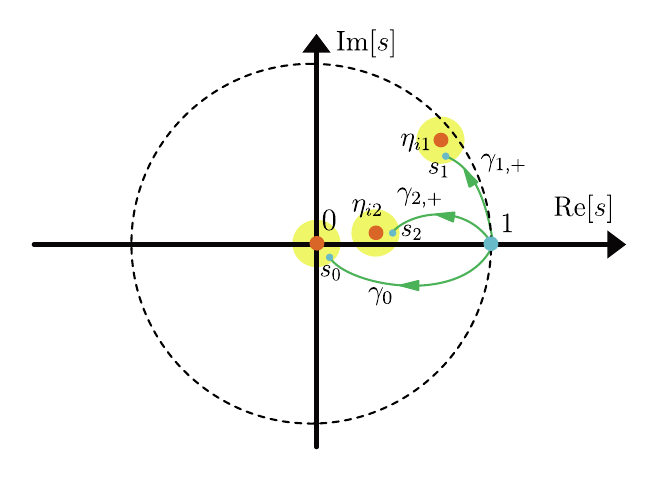}
    \caption{Contours used in the solution of the spectral equation  (\ref{eq:ODE_lattices})}
    \label{fig:lattice_ODE_contours}
\end{figure}

Similarly to the continuous case let us introduce connection matrices by solving (\ref{eq:ODE_lattices}) along contours shown in Figure~\ref{fig:lattice_ODE_contours}. 
It then follows that, in a neighbourhood of the singular points, the following relations hold:
\begin{align}
\label{eq:con_mat_def_lat1}
(\rmE_1(s_j),\rmE_2(s_j)) &= (\rmZ^2_j(s_j),\rmZ^2_j(s_j))\rmM^{j,+}, \\
\label{eq:con_mat_def_lat2}
(\rmE_1(s_0),\rmE_2(s_0)) &= (\rmW_1(s_0),\rmW_2(s_0))\rmM^0.
\end{align}
Here $\rmM^{j,+}$ and $\rmM^0$ are the corresponding connection matrices, which depend only on the parameters $\alpha_j$. The points $s_j$ are chosen in a sufficiently small neighbourhood of $\eta_{{\rm i}j}$, and point $s_0$ lies in a neighbourhood of zero. 

Introduce also connection matrices that connect solutions in the vicinity of $0$ and $\eta_{{\rm i}j}$:
\[
(\rmZ^j_1(s_j),\rmZ^j_2(s_j)) = (\rmW_1(s_0),\rmW_2(s_0))\rmM^{j,+,0}.
\]

As in the continuous case, the connection matrices admit a representation in terms of the ordered-exponential (OE) operator:
\begin{align}
\label{eq:OE_con_Mat_c}
\rmM^{j,+} &= (\rmZ_1^j(s_j),\rmZ^j_2(s_j))^{-1}\rmOE\left[\int_{\gamma_{j,+}} \rmK_d(\tau) d\tau\right],
\\
\label{eq:OE_con_Mat_b}
\rmM^0 &= (\rmW_1(s_0),\rmW_2(s_0))^{-1}\rmOE\left[\int_{\gamma_0} \rmK_d(\tau) d\tau\right],\\
\rmM^{j,+,0} &= (\rmW_1(s_0),\rmW_2(s_0))^{-1}\rmOE\left[\int\limits_{-\gamma_{j,+}+\gamma_\infty} \rmK_d(\tau) d\tau\right](\rmZ^j_1(s_j),\rmZ^j_2(s_j)).
\end{align}

Similarly to the continuous case one can show that the coefficient of ODE (\ref{eq:ODE_lattices}) should satisfy the following global restrictions:
\begin{align}
\label{eq:gl_restr_discr1}
M^{1,+,0}_{1,2} = 0,\quad M^{2,+,0}_{1,2} = 0,\\
\label{eq:gl_restr_discr2}
M^{1,+}_{2,1}+M^{1,+}_{2,2}=0,\quad M^{2,+}_{2,1}+M^{2,+}_{2,2}=0,
\end{align}
where 
\[
\rmM^{j,+,0} = \rmM^{0}\left({\rmM}^{j,+}\right)^{-1}.
\]
The constant $A_d$  in (\ref{eq:start_cond_discr}) can be expressed as follows:
\begin{equation}
\label{eq:A_const_discr}
A_d = \frac{M^0_{1,2}-M^0_{1,1}}{\det \rmM^0}.
\end{equation}

One notable difference from the continuous problem is that the OE integration is performed along contours of finite length.



\subsection{Numerical solution of the spectral equation}
We solve the diffraction problem for a finite discrete Dirichlet strip using the ODE system (\ref{eq:ODE_lattices}). First, the unknown constants in the coefficient matrix $\rmK_d$ are determined from solving (\ref{eq:gl_restr_discr1}) and (\ref{eq:gl_restr_discr2}). Although this step can be carried out using a gradient-descent algorithm, in the present work we use MATLAB's \texttt{fsolve} function. A natural choice of initial guess is given by the parameter values associated with the outer solution described below.

In order to obtain a reliable numerical procedure, we need  to introduce a robust way to compute the matrices $\rmM^{j,+}$ and $\rmM^{0}$. Indeed, a computation based on the definitions (\ref{eq:con_mat_def_lat1}) and ((\ref{eq:con_mat_def_lat2})) is numerically unstable. Consider for example $\rmM^{1,+}$. Formally, for given values of the parameters $\alpha_j$, it can be computed as
\[
(\rmZ^1_1,\rmZ^1_2)^{-1}\rmOE\left[\int_{\gamma_{1,+}} \rmK_d(s) ds\right], 
\]
where  the solutions $\rmZ^1_j$ are computed via the Frobenius series (\ref{eq:Z1_as}). where the solutions $\rmZ^1_j$ are computed using the Frobenius series \eqref{eq:Z1_as}. The matrix $(\rmZ^1_1,\rmZ^1_2)$ is ill-conditioned because the norms of its columns, $\rmZ^1_1$ and $\rmZ^1_2$, differ significantly (see~(\ref{eq:Z1_as})). Consequently, computing the inverse of $(\rmZ^1_1,\rmZ^1_2)$ leads to substantial numerical errors.  Instead, let us study the monodromy matrix $\rmL^1$ about the point $\eta_{\rm i1}$.
We have:
\begin{align}
\rmI = (\rmZ^1_1,\rmZ^1_2)\rmM^{1,+}\\
\rmL^1 = (-\rmZ^1_1,\rmZ^1_2)\rmM^{1,+}.
\end{align}
Direct check shows that the eigenvectors of $\rmL^1$ are columns of $(\rmM^{1,+})^{-1}$. Additionally,  $\rmL^1$ can be expressed in terms of the ordered exponential:
\[
\rmL^1 = \rmOE\left[\int_{\tilde \gamma_{1,+}} K(s) ds\right].
\]
The loop $\tilde \gamma_{1,+}$ can be deformed in such a way that it is not passing close to any singularities of the spectral equation, thus $\rmL^1$ can be computed in a numerically robust way.
We should note that the idea to compute monodromy matrix instead of the connection matrix for numerical stability was proposed in \cite{SHANIN2011}. The relationship between the connection and monodromy matrices for arbitrary characteristic exponents is derived in Appendix~\ref{app:B}.

Note that this approach is not applicable to the computation of $\rmM^0$, since the monodromy around $0$ is trivial. In this case, however, the Frobenius series approach remains robust. Furthermore, to evaluate $(\ref{eq:gl_restr_discr1})$ it is sufficient to compute only the two entries $M^0_{1,1}$ and $M^0_{1,2}$. This can be achieved by constructing a Frobenius series for the fundamental solution $\rmW_2$ (see~\ref{eq:W1_W2_sols}), which is regular in a neighbourhood of $0$, and subsequently solving the spectral equation along the contour $-\gamma_0$ as follows from (\ref{eq:OE_con_Mat_b}).

Once (\ref{eq:gl_restr_discr1}) and (\ref{eq:gl_restr_discr2}) have been solved, it is necessary to verify that $0$ is not a logarithmic singular point of (\ref{eq:ODE_lattices}). This can be done by computing the corresponding monodromy matrix, which should reduce to the identity matrix in this case.  Alternatively, one can verify the corresponding algebraic criterion (\ref{eq:log_resctriction})  presented in Appendix~\ref{app:a}.

The solution of the original problem can then be recovered by solving \eqref{eq:ODE_lattices} along the unit circle with the initial condition \eqref{eq:start_cond_discr} with $A_d$ defined by \eqref{eq:A_const_discr}, thereby obtaining $U_0^j(s)$. In practice, the constant $A_d$ can be obtained by normalising the field values in such a way that (\ref{eq:source_amp_lattice}) is satisfied. The ``normal derivative'' of the field on the surface of the strip is recovered using the inverse Z-transform:
\[
\ptl_{(m,0)}[u^j] =  -\frac{1}{2\pi i}\int_\sigma s^{m-1}\Upsilon(s)U_0^j(s)ds,
\]
where $\sigma$ is the unit circle bypassed in the positive direction.
Then, the field can be recovered everywhere using the Green's reconstruction formula.

\begin{figure}
    \centering
    \includegraphics[width=0.9\linewidth]{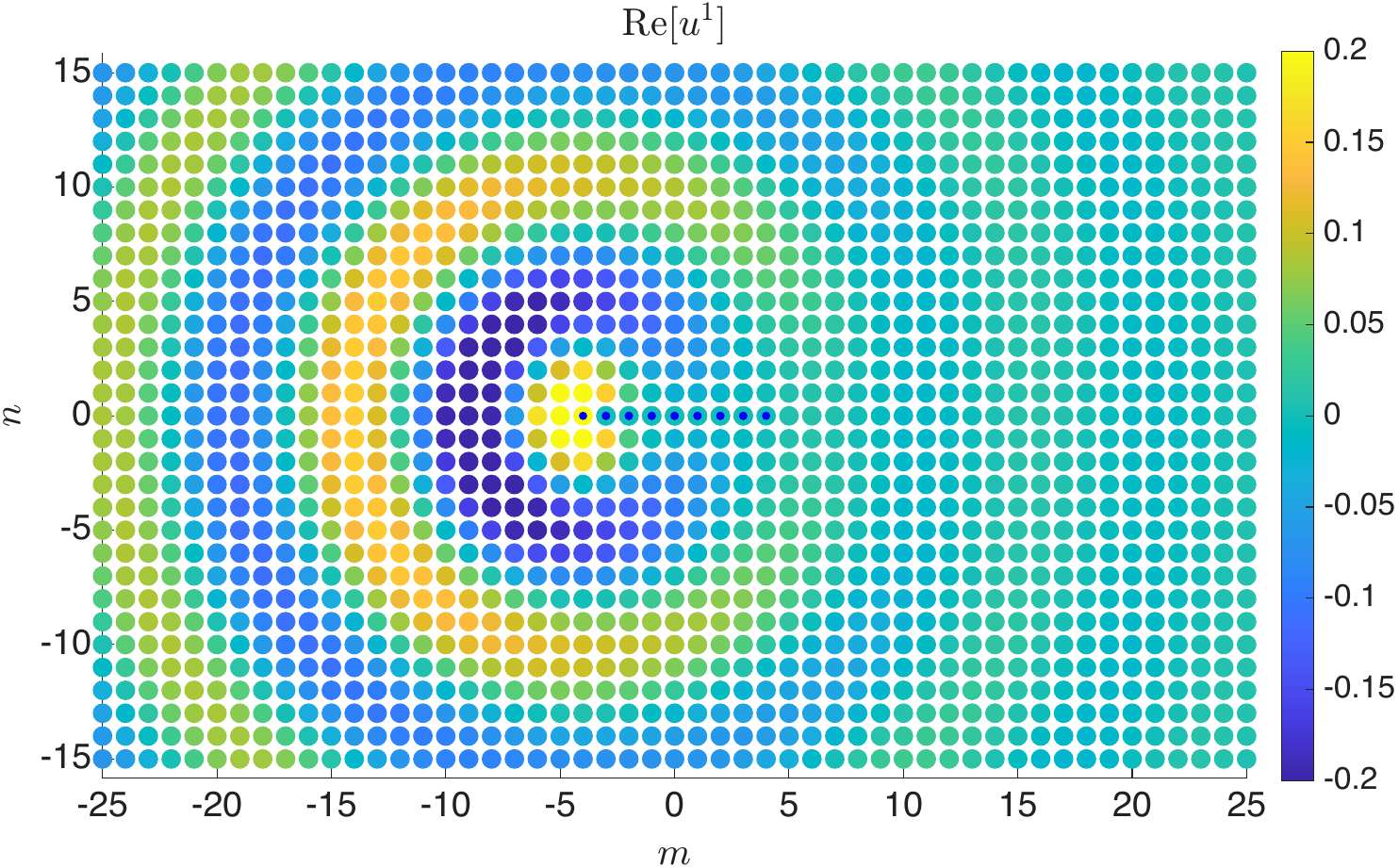}
    \caption{Real part of $u^1(m,n)$ recovered by solving the spectral equation} 
    \label{fig:field_ode}
\end{figure}

We present the results of numerical computations (the real part of $u^1(m,n)$) for $N=4$, $\lk=0.6+0.02i$, and $\varkappa=1$ in Figure~\ref{fig:field_ode}. For further details of the numerical implementation, the interested reader is referred to~\cite{github_ODE}.

We note that, formally, the procedure based on the solution of the spectral equation does not depend directly on the size of the scatterer $N$. However, the accuracy of the numerical evaluation of the global restrictions (\ref{eq:gl_restr_discr1}) and (\ref{eq:gl_restr_discr2}) is sensitive to the choice of integration contours. Numerical experiments indicate that the accuracy deteriorates as $N$ increases. Nevertheless, we believe that, with further development, the proposed approach can form the basis of an efficient numerical scheme for arbitrary values of $N$. A rigorous numerical investigation of the method, however, lies beyond the scope of the present work and is therefore left for future research. Consequently, the results shown in Figure~\ref{fig:field_ode} should be viewed primarily as illustrations of the method and as an indirect validation of the ODE-based approach developed above.

\subsection{Asymptotic study}
\label{sec:strip_asymptotics}
Let us introduce the change of variable $\xi = \log(s)/(ih)$ and analyse the resulting singularly perturbed system. The matrices \(\rmG\), \(\rmK^{ij}\), and \(\rmK^{oj}\) depend regularly on the parameter \(h\). 
However, for the continuum limit to make sense the length of the strip $N$ should grow such that 
\[
a \equiv Nh
\] 
remains constant. It follows from the representation \eqref{eq:G_param} that $\rmG$ can be  presented in the form
\[
\rmG(h) = N\rmG_0(h) + \rmG_1(h) = \frac{a}{h}\rmG_0(h) + \rmG_1(h),
\]
where $\rmG_j(h)$ are regular functions of $h$. Studying the later as $h\to 0$  we obtain
\[
\rmG(h) = \frac{1}{h}
\begin{pmatrix}
-a & 0\\
0 & a
\end{pmatrix}
+ O(1).
\]
Similarly, the matrices $\rmK^{ij}$, $\rmK^{oj}$ remain regular as $h\to 0$ for $Nh = a$. 

Seeking a solution of the form 
\[
\rmU^i(\xi) = \rmU^i_0(\xi) + h\rmU^i_1(\xi) + \cdots,
\]
where $\rmU^i(\xi) = \rmU(\exp\{i\xi h\})$
and collecting the leading order terms, we get
\begin{equation}
\label{strip_inner}
\frac{d}{d\xi}\rmU^i_0(\xi) = \left[\begin{pmatrix}
-ia & 0\\
0 & ia
\end{pmatrix}+ \frac{\hat\rmK^{i1}}{\xi-k} + \frac{\hat\rmK^{o1}}{k+\xi}\right]\rmU_0^i(\xi),
\end{equation}
where we denoted
\[
\hat\rmK^{i1} = \lim_{h\to 0}\rmK^{i1}, \quad  \hat\rmK^{o1} = \lim_{h\to 0}\rmK^{o1}, \text{ such that } Nh = a,
\]
Furthermore, the matrices \(\hat{\rmK}^{i1}\) and \(\hat{\rmK}^{o1}\) satisfy the limiting version of the global restrictions \eqref{eq:gl_restr_discr1} and \eqref{eq:gl_restr_discr2}. In the limit \(h\to 0\), these restrictions reduce precisely to \eqref{eq:gl_restr_cont}. Indeed, consider for example (\ref{eq:OE_con_Mat_c}) for $j=1$. We have
\begin{align}
\rmZ_j^1(s) \to  \rmZ_j(\xi), \quad \gamma_{1,+} \to\gamma_+,\quad \rmK_d(s) \to \rmK_c(\xi).
\end{align}
Thus
\[
\rmM^{1,+} \to \rmM^{+}, \text{ as } h\to 0.
\]
Thus, (\ref{strip_inner}) reduces to (\ref{eq:matrix_ODE}).

The solution of \eqref{strip_inner} is known up to a multiplicative constant. To find this constant we should match the inner solution with the outer one. Choose the variable $\zeta = \xi h$ and study the problem as $h\to 0$. 


Let us seek the outer solution in the following form: 
\[
\rmU^o(\zeta) = \begin{pmatrix}
  s^{-N+1} & 0\\
  0 & s^N
\end{pmatrix}
\left(\rmU_0^o(\zeta) + h\rmU_1^0(\zeta)+ \ldots\right),
\]
where $\rmU^o(\zeta) = \rmU(\exp\{i\zeta\})$.
Substituting the latter into (\ref{eq:ODE_lattices}) and keeping the leading terms we get:
\begin{equation}
\label{eq:u_out_strip}
\frac{d}{ds}\rmU_0^o(\zeta) = \left[\frac{\tilde\rmK^{i1}}{s-\eta_{\rm i1}(0)} + \frac{\tilde\rmK^{i2}}{s-\eta_{\rm i2}(0)} + \frac{\tilde\rmK^{o1}}{s-\eta_{\rm o1}(0)} + \frac{\tilde\rmK^{o2}}{s-\eta_{\rm o2}(0)}\right]\rmU_0^o(\zeta),
\end{equation}
where we introduced the notation:
\[
\tilde\rmK^{ij} = \lim_{h\to 0}\begin{pmatrix}
\rmK^{ij}_{11} & 0\\
0 & \rmK^{ij}_{22}
\end{pmatrix}, \quad \tilde\rmK^{ij} = \lim_{h\to 0}\begin{pmatrix}
\rmK^{oj}_{11} & 0\\
0 & \rmK^{oj}_{22}
\end{pmatrix}.
\]
 Since the matrices $\tilde\rmK^{ij}$ are diagonal, and  the exponents of the solutions are $-1/2,0$, we obtain
\[
\tilde\rmK^{ij} = \begin{pmatrix}
-1/2 & 0 \\
0 & 0
\end{pmatrix}, \quad \tilde\rmK^{oj} = \begin{pmatrix}
0 & 0 \\
0 & -1/2
\end{pmatrix}.
\]

Hence, (\ref{eq:u_out_strip}) reduces to two independent first-order ODEs:
\begin{align}
\label{eq:outer_strip1}
\frac{d}{ds}U^{1o}_{0}(\zeta) =-\left(\frac{1}{2(s-\eta_{\rm i2}(0))} +\frac{1}{2(s-1)}\right)U^{1o}_{0}(\zeta),\\
\label{eq:outer_strip2}
\frac{d}{ds}U^{2o}_{0}(\zeta) =-\left(\frac{1}{2(s-\eta_{\rm o2}(0))} +\frac{1}{2(s-1)}\right)U^{2o}_{0}(\zeta).
\end{align}
Taking into account the difference in definitions (\ref{eq:Uj0_strip_lattice}) and (\ref{eq:Upm_half_plane_lattice}), the ODEs (\ref{eq:outer_strip1}) and (\ref{eq:outer_strip2}) can be reduced to (\ref{eq:half_plane_outer}).
Thus, the outer problem admits the following solution:
\[
\rmU^o_0(\zeta) = \varkappa\begin{pmatrix}
\dfrac{1}{\sqrt{(\exp\{i\zeta\}-\eta_{\rm i1}(0))(\exp\{i\zeta\}-\eta_{\rm i2}(0))}}\\
\dfrac{\sqrt{\eta_{\rm o1}(0)\eta_{\rm o2}(0)}}{\sqrt{(\exp\{i\zeta\}-\eta_{\rm o1}(0))(\exp\{i\zeta\}-\eta_{\rm o2}(0))}}
\end{pmatrix}.
\]
Let us match the outer and the inner solution. Introducing the inner variable $\xi$, and expanding  $\rmU^o_0$, we obtain at the leading order:
\begin{equation}
\label{eq:outer_inner}
(\rmU^o_0(\zeta))^i = \frac{\varkappa}{\sqrt{i\xi h}}\begin{pmatrix}
\dfrac{1}{\sqrt{1-\eta_{\rm i2}(0)}}\\
\dfrac{\sqrt{\eta_{\rm o2}(0)}}{\sqrt{1-\eta_{\rm o2}(0)}}
\end{pmatrix},
\end{equation}
where $(\cdot)^i$ denotes the inner expansion of a function.
Then, let us introduce a new unknown that takes into account exponential behaviour in the inner solution:
\[
\bar\rmU^i_0 \equiv \begin{pmatrix}
  \exp\{ia\xi\} & 0\\
  0 & \exp\{-ia\xi\}
\end{pmatrix}
 \rmU^i_0.
\]
Introducing the outer variable $\zeta$, and expanding  $\bar \rmU^i_0$, we obtain at the leading order:
\begin{equation}
\label{strip_inner_laplace}
\frac{d}{d\xi}\left(\bar\rmU^i_0(\xi)\right)^o = \left[\frac{\tilde\rmK^{i1}+\tilde\rmK^{o1}}{\xi}\right]\left(\bar\rmU^i_0(\xi)\right)^o,
\end{equation}
where $(\cdot)^o$ denotes the outer expansion of a function.
The solution of the latter  that matches the continuous solution is given by
\begin{equation}
\label{eq:inner_outer}
\left(\bar\rmU^i_0(\xi)\right)^o = 
\frac{i}{h\sqrt{\xi}}
\begin{pmatrix}
1\\
-i
\end{pmatrix},
\end{equation}
where we took into account that 
\[
V^j_\pm(\xi) \to U^j_\pm(\exp\{i\xi h\})h, \quad \text{as } h\to 0.
\]

Matching \eqref{eq:inner_outer} and \eqref{eq:outer_inner} according to Van Dyke's principle, we obtain expression \eqref{eq:kappa} for $\varkappa$. Note that the source amplitude $\varkappa$ is the same for the half-plane and strip problems and is independent of the length of the strip. This follows from the interpretation given below and is also supported by the alternative approach based on the diffraction series that is introduced in Section~\ref{sec: diff_series}.

The asymptotic procedure developed in this section admits a clear physical interpretation. Indeed, the discrete problem contains the corresponding continuous problem as its inner solution. The outer solution consists of two half-plane problems for the discrete Laplace equation that describe the behaviour of the strip edges. Finally, the inner and outer solutions are matched in an overlap region governed by the continuous Laplace problem for the corresponding half-planes. 


\section{Continuum limit via the diffraction series}
\label{sec: diff_series}
A classical approach to diffraction by a strip is based on the construction of diffraction series, whereby successive diffraction events at the strip edges are accounted for iteratively and the solution is represented as a Schwarzschild series \cite{Schwarzschild1901,Shanin2003a}. It is known that such a series is convergent~\cite{Ufimtsev2003}.  An analogous series representation was obtained and convergence analysed in \cite{Kisil2018} through a direct analysis of the associated Wiener--Hopf problem. Following the same idea, one can introduce a diffraction series for the discrete problem. Such a series was recently derived in \cite{medvedeva2024diffraction} from the Wiener--Hopf perspective and further studied in \cite{Kisil2026}. Here, however, we adopt the physical interpretation in terms of successive diffraction events. An important observation is that each diffraction event can be associated with a half-plane problem with inhomogeneous boundary conditions. Consequently, the analysis developed in Section~\ref{sec:2} can be applied to each term of the diffraction series individually. This makes it possible to show that every term in the diffraction series for the discrete problem has the corresponding term of the continuous diffraction series as its inner asymptotic solution.

Below, we introduce diffraction series representations for both the continuous and discrete problems and briefly outline the corresponding asymptotic analysis.

\subsection{The continuous problem}


For definiteness, let us consider the edge Green's function $v(x,y)\equiv v^1(x,y)$. Let us write it as the series
\begin{equation}
v(x,y) = \sum_{p=0}^{\infty}\left(v^{(p)}_l(x,y)+v^{(p)}_r(x,y)\right),    
\end{equation}
where each term satisfies the Dirichlet boundary condition on large half-planes 
\[
    \begin{cases}
      v^{(p)}_l(x,0) = 0 & x<a,\\
      v^{(p)}_r(x,0)  = 0& x>-a.\\
    \end{cases}  
\]
Each term compensates the inhomogeneity of the normal derivative of the field created on a complementary half-line by the previous term:
\[
    \begin{cases}
      \dfrac{\ptl }{\ptl y}v^{(p)}_l(x,0) = -\dfrac{\ptl }{\ptl y}v^{(p-1)}_r(x,0) & x>a,\\
      \dfrac{\ptl }{\ptl y}v^{(p)}_r(x,0)  = -\dfrac{\ptl }{\ptl y}v^{(p-1)}_l(x,0)& x<-a.\\
    \end{cases} 
\]
The zeroth term corresponds to the edge Green's function of the half-plane problem:
\[
    \begin{cases}
      v^{(0)}_l(x,y) = 0\\
      v^{(0)}_r(x,0)  = -\dfrac{1}{\sqrt{\pi}} r_1^{-1/2}\sin\left(\dfrac{\varphi_1}{2}\right),\\
    \end{cases}  
\]
Here $r_1,\varphi_1$ are local polar coordinates in the vicinity of the left edge.
Thus, each term can be linked to a scalar Wiener--Hopf diffraction problem:
\begin{align}
V_{-,l}^{(p)}(\xi)  -i\gamma(\xi)V_{+,l}^{(p)}(\xi) = F^{(p-1)}_{+,l}(\xi)\\
i\gamma(\xi) V_{-,r}^{(p)}(\xi)  - V_{+,r}^{(p)}(\xi) = F^{(p-1)}_{-,r}(\xi),
\end{align}
where
\[
V_{-,l}^{(p)}(\xi) = \int_{-\infty}^a\frac{\ptl}{\ptl y} v^{(p)}_l(x,0)\exp\{i\xi x\} dx, \quad 
V_{+,l}^{(p)}(\xi) = \int_{a}^\infty v^{(p)}_l(x,0)\exp\{i\xi x\} dx,
\]
\[
V_{-,r}^{(p)}(\xi) = \int_{-\infty}^{-a} v^{(p)}_r(x,0)\exp\{i\xi x\} dx, \quad 
V_{+,l}^{(p)}(\xi) = \int_{-a}^\infty\frac{\ptl}{\ptl y}v^{(p)}_r(x,0)\exp\{i\xi x\} dx.
\]
\[
F^{(p)}_{+,l}(\xi) = \int_{a}^\infty \frac{\ptl}{\ptl y} v^{(p)}_r(x,0)\exp\{i\xi x\} dx, \quad
F^{(p)}_{-,r}(\xi) = \int_{-\infty}^{-a}\frac{\ptl}{\ptl y}v^{(p)}_l(x,0)\exp\{i\xi x\} dx.
\]

\subsection{The lattice problem}
Similarly, let us consider the edge Green's function $u(m,n)\equiv u^1(m,n)$. Let us write it as the series
\begin{equation}
\label{eq:dif_series_lattice}
u(m,n) = \sum_{p=0}^{\infty}\left(u^{(p)}_l(m,n)+u^{(p)}_r(m,n)\right),
\end{equation}
where $u^{(p)}_l(m,n)$ and $u^{(p)}_r(m,n)$ are subject to the Dirichlet boundary conditions:
\[
    \begin{cases}
      u^{(p)}_l(m,0) = 0 & m\leq N,\\
      u^{(p)}_r(m,0)  = 0& m\geq-N.\\
    \end{cases}  
\]
Moreover, each term compensates the inhomogeneity of the lattice normal derivative of the field created on a complementary half-line by the previous term:
\[
    \begin{cases}
      \ptl_{m,0}[u^{(p)}_l] = -\ptl_{m,0}u^{(p-1)}_r(m,0) & m > N,\\
      \ptl_{m,0}[u^{(p)}_r]  = -\ptl_{m,0}u^{(p-1)}_l(m,0)& m > -N.\\
    \end{cases} 
\]
The zeroth term corresponds to the edge Green's function of the lattice half-plane problem:
\[
    \begin{cases}
      u^{(0)}_l(m,n) = 0\\
      u^{(0)}_r(m,n)  = u^g_r(m,n),\\
    \end{cases}  
\]
where $u^{g}_r(m,n)$ is the edge Green's function of the corresponding half-plane problem: 
\[
u^{g}_r(m,n) =  \frac{1}{2\pi i}\int_{\sigma}\frac{s^{m-N}q^n}{s(q-q^{-1})}\frac{\varkappa}{2}\sqrt{(s^{-1}-\eta_{\rm o1})(s^{-1}-\eta_{\rm o2})}ds,
\]
where $\varkappa$ is the source amplitude defined by (\ref{eq:source_amp_lattice}).
Once again, each term can be linked to a scalar Wiener--Hopf problem:
\begin{align}
\label{eq:WH_series_discrete1}
V_{-,l}^{(p)}(s)  -\Upsilon(s)V_{+,l}^{(p)}(s) &= F^{(p-1)}_{+,l}(s)\\
\Upsilon(s) V_{-,r}^{(p)}(s)  - V_{+,r}^{(p)}(s) &= F^{(p-1)}_{-,r}(s),
\label{eq:WH_series_discrete2}
\end{align}
where
\begin{align*}
V_{-,l}^{(p)}(s) &= \sum_{m = -\infty}^N\ptl_{(m,0)} u^{(p)}_l s^m, \quad 
V_{+,l}^{(p)}(\xi) = \sum_{m = N+1}^\infty u^{(p)}_l(m,0)s^m,\\
V_{-,r}^{(p)}(\xi) &= \sum_{m=-\infty}^{-N-1}u^{(p)}_r(m,0)s^m, \quad 
V_{+,l}^{(p)}(\xi) = \sum_{m=-N}^{\infty}{\ptl}_{(m,0)}u^{(p)}_r(m,0)s^m.\\
F^{(p)}_{+,l}(\xi) &= \sum_{m = N+1}^\infty {\ptl}_{(m,0)}u^{(p)}_r(m,0)s^m, \quad
F^{(p)}_{-,r}(\xi) = \sum_{-\infty}^{-N-1} {\ptl}_{(m,0)}u^{(p)}_l(m,0)s^m.
\end{align*}
\subsection{Asymptotic analysis}
The field on the lattice can be analysed asymptotically using the framework developed in Section~\ref{sec:2}. However, passing from the asymptotics of individual diffraction terms to those of the full field requires care: convergence of the diffraction series does not by itself justify summing the termwise asymptotic expansions. In particular, the asserted $O(h)$ error requires control of the accumulated remainder, for example through bounds of the form
\[
\left|
u_l^{(p)}(m,n)+u_r^{(p)}(m,n)
-v_l^{(p)}(mh,nh)-v_r^{(p)}(mh,nh)
\right|
\leq h C_p,
\qquad
\sum_{p=0}^{\infty} C_p<\infty,
\]
where the constants $C_p$ are independent of $h$ and uniform over the
spatial region under consideration. Such bounds could be obtained through the framework developed in~\cite{Kisil2026}. Provided such summable remainder
bounds hold, summing the termwise asymptotic representations yields
\[
u(m,n)=v(x,y)+O(h),
\qquad x=mh,\quad y=nh,\quad Nh=a.
\]
Similarly, for the outer problem, the zeroth diffraction term gives
the leading contribution as $h\to 0$. Provided the sum of the
higher-order diffraction terms is $O(h)$, one obtains
\[
u(m,n)=\tilde{u}^{g}_{r}(m,n)+O(h), \quad \tilde{u}^{g}_{r}= \lim_{h\to 0}{u}^{g}_{r}(m,n).
\]
These asymptotic results are consistent with those obtained earlier
using the spectral-equation (ODE) approach.


\section{Future research directions and potential applications to numerical analysis} 
\label{sec: future_research} 

\begin{figure} 
\centering 
\includegraphics[width=0.8\linewidth]{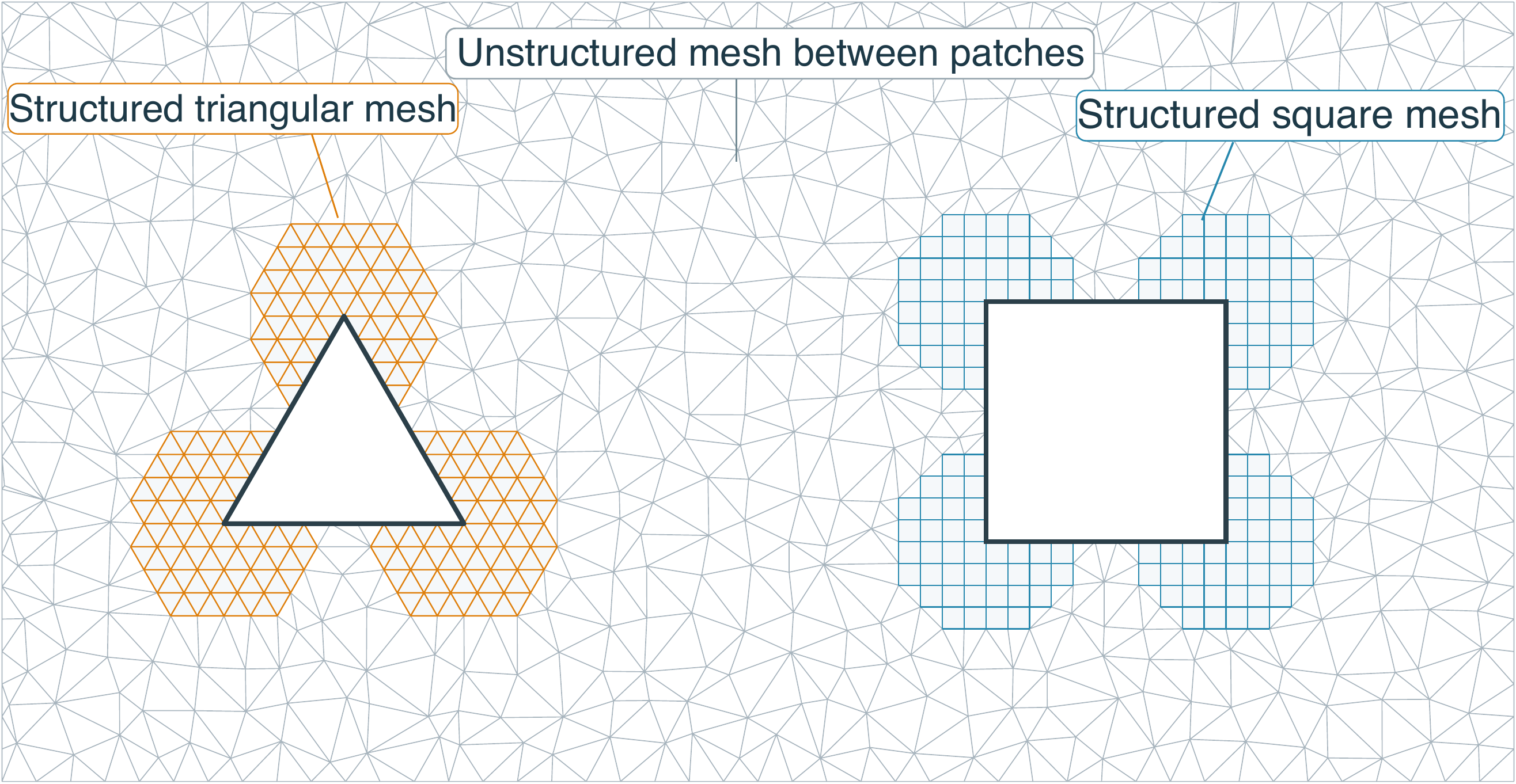} 
\caption{A sketch of a mesh that is structured in the vicinity of the corners of a scatterer and unstructured elsewhere.} 
\label{fig:general_mesh} 
\end{figure}

Using an integral representation analogous to \eqref{eq:field_integral}, one can establish, for the strip problem, a limit similar to \eqref{eq:Field_limit} together with a uniform asymptotic expansion of the form \eqref{eq:unif_as_half_plane_xi_b}. Importantly, the residual term can still be computed analytically and expressed in terms of solutions of the discrete Laplace equation in the associated half-planes. Consequently, it can be employed as a correction term to improve the accuracy of numerical approximations to the corresponding continuous problem. We expect similar results to hold for more general discretisations of the Laplace operator, including the nine-point schemes frequently encountered in finite-element computations. Moreover, the approach should extend naturally to scatterers of arbitrary shape. On a square lattice, the local geometric configurations responsible for diffraction are limited to edges and right-angle corners. However, the ideas developed in the present work are not restricted to square grids and can, in principle, be applied to arbitrary regular meshes. From a practical perspective, it is sufficient to impose mesh regularity only in a neighbourhood of the corner points, where the residual term \(r(x,y)\) remains significant. An example of such a mesh is shown in Figure~\ref{fig:general_mesh}. In this setting, the residual term becomes a linear combination of solutions of canonical discrete diffraction problems associated with individual corners. 

The proposed approach is conceptually related to enriched finite-element and boundary-element methods~\cite{Grisvard1985,Dauge1988,Cai2001}. The principal distinction is that the influence of corner singularities is incorporated through solutions of canonical \emph{discrete} diffraction problems rather than through singular functions derived from the corresponding continuous model. The main limitation of the method is the requirement that the mesh possess a prescribed local structure near corner points. 
However, the discrete solutions are not singular themselves, which can be more advantageous from a computational point of view.

\section{Conclusion}
\label{sec:concl}
In this work we developed a framework for studying continuum limits of discrete diffraction problems through Wiener–Hopf formulations and matched asymptotic expansions. The central observation is that the discrete Wiener–Hopf problem can be reformulated as an ordinary differential equation whose inner asymptotic limit coincides with the corresponding continuous diffraction problem,  while the outer solution is determined by a discrete Laplace problem. Matching these solutions yields both the limiting behaviour and correction terms describing lattice effects.

The method was first illustrated for diffraction by a half-plane. In this case, the reduction to a scalar differential equation allowed us to establish the continuum limit explicitly and to derive the asymptotic relation between discrete and continuous solutions.  

The same ideas were then extended to diffraction by a finite strip. Using the spectral equation method, we reduced both continuous and discrete strip problems to matrix differential equations (spectral equations) with rational coefficients. For the discrete problem we derived a new spectral equation possessing six regular singular points. By analysing the limiting behaviour of the spectral equation and of the associated connection matrices, we showed that the continuous strip problem arises as the inner asymptotic limit of the discrete formulation. The resulting framework extends naturally to matrix Wiener–Hopf problems, in contrast to earlier approaches based directly on matched asymptotics of scalar Wiener–Hopf equations.

The analysis further suggests a practical interpretation of the continuum limit. The leading discrepancy between discrete and continuous models is generated predominantly by diffraction at boundaries and corners, whereas wave propagation in the bulk is already well approximated by the lattice description. This observation motivates the use of structured local meshes near corners together with unstructured meshes elsewhere, where correction terms can be constructed from canonical discrete diffraction problems.


\section{Declaration of AI use}
The authors used ChatGPT (OpenAI) and Microsoft Copilot to check grammar and improve the phrasing and readability of the manuscript. Figure~\ref{fig:general_mesh} was initially generated using Microsoft Copilot and subsequently refined manually by the authors. The authors reviewed and edited all AI-assisted content and take full responsibility for the final manuscript.

\section{Acknoledgements}
 A.V.K. is supported by a Royal Society
Dorothy Hodgkin Research Fellowship, which also supported A.I.K via the Royal Society Research Fellows Enhanced Research Expenses.
Authors gratefully acknowledge the support of the EU H2020 grant MSCA-RISE-2020-101008140-EffectFact. The authors would also like to thank the Isaac Newton Institute for Mathematical Sciences (INI) for their support and hospitality during the programme ``WHT Follow on: the applications, generalisation and implementation of the Wiener--Hopf Method''(WHTW02), where work on this paper was undertaken and supported by EPSRC grant no EP/R014604/1.



\bibliography{bibliography}

@unpublished{Kisil2026,
  author = {Kisil, A. V. },
  title  = {Error Bounds and the Continuum Limit of a {Wiener--Hopf} Iteration for Finite Toeplitz Systems},
  note   = {Manuscript in preparation},
  year   = {2026}
}

@article{craster2003embedding,
  title = {Embedding formulae in diffraction theory},
  author = {Craster, R. V. and Shanin, A.V.  and Doubravsky, E. M.},
  journal = {Proc. R. Soc. A: Math. Phys. Eng. Sci.},
  fjournal = {Proceedings of the Royal Society of London. Series A: Mathematical, Physical and Engineering Sciences},
  volume = {459},
  number = {2038},
  pages = {2475--2496},
  year = {2003},
  doi = {10.1098/rspa.2002.1104},
  publisher = {The Royal Society},
}

@article{Biggs2006,
  author = {Biggs, N. R. T.},
  journal = {Wave Motion},
  title = {A new family of embedding formulae for diffraction by wedges and polygons},
  year = {2006},
  issn = {0165-2125},
  month = aug,
  number = {7},
  pages = {517--528},
  volume = {43},
  doi = {10.1016/j.wavemoti.2006.04.002},
  publisher = {Elsevier BV},
}

@article{Korolkov2025,
  title = {On an analogy between the {Wiener--Hopf} formulations of discrete and continuous diffraction problems},
  author = {Korolkov, A. I. and Assier, R. C. and Kisil, A. V.},
  journal = {IMA Journal of Applied Mathematics},
  volume = {90},
  number = {6},
  pages = {628--667},
  year = {2025},
  publisher = {Oxford University Press},
  doi = {10.1093/imamat/hxag004},
  url = {https://doi.org},
}

@article{Shanin2020,
  author = {Shanin, A. V. and Korolkov, A. I.},
  journal = {Wave Motion},
  title = {{S}ommerfeld-type integrals for discrete diffraction problems},
  year = {2020},
  issn = {0165-2125},
  month = sep,
  pages = {102606},
  volume = {97},
  doi = {10.1016/j.wavemoti.2020.102606},
  publisher = {Elsevier BV},
}

@article{Shanin2003,
  author = {Shanin, A. V.},
  journal = {Q. J. Mech. Appl. Math.},
  fjournal = {The Quarterly Journal of Mechanics and Applied Mathematics},
  title = {Diffraction of a Plane Wave by Two Ideal Strips},
  year = {2003},
  issn = {1464-3855},
  month = may,
  number = {2},
  pages = {187--215},
  volume = {56},
  doi = {10.1093/qjmam/56.2.187},
  publisher = {Oxford University Press (OUP)},
}

@book{Olver2014,
  author = {Olver, F. W. J.},
  publisher = {Elsevier Science},
  title = {Asymptotics and Special Functions},
  year = {2014},
  address = {Burlington},
  isbn = {9780125258500},
  pagetotal = {589},
  ppn_gvk = {813306442},
}

@book{Nayfeh2000,
  title = {Perturbation Methods},
  isbn = {9783527617609},
  url = {http://dx.doi.org/10.1002/9783527617609},
  doi = {10.1002/9783527617609},
  publisher = {Wiley},
  author = {Nayfeh, A. H.},
  year = {2000},
  month = Aug,
}

@article{Shanin2015,
  author = {Shanin, A. V. and Korolkov, A. I.},
  journal = {The Quarterly Journal of Mechanics and Applied Mathematics},
  title = {Diffraction by an impedance strip {I}. {R}educing diffraction problem to {R}iemann–{H}ilbert problems},
  year = {2015},
  issn = {1464-3855},
  month = jul,
  number = {3},
  pages = {321--339},
  volume = {68},
  doi = {10.1093/qjmam/hbv010},
  publisher = {Oxford University Press (OUP)},
}

@article{SHANIN2011,
  title = {NUMERICAL PROCEDURE FOR SOLVING THE STRIP PROBLEM BY THE SPECTRAL EQUATION},
  volume = {19},
  issn = {1793-6489},
  url = {http://dx.doi.org/10.1142/S0218396X1100433X},
  doi = {10.1142/s0218396x1100433x},
  number = {03},
  journal = {Journal of Computational Acoustics},
  publisher = {World Scientific Pub Co Pte Lt},
  author = {Shanin, A. V. and Valyaev, V. Yu.},
  year = {2011},
  month = Sept,
  pages = {269–290},
}

@article{medvedeva2024diffraction,
  title = {Diffraction by a set of collinear cracks on a square lattice: an iterative {W}iener--{H}opf method},
  author = {Medvedeva, E. and Assier, R. and Kisil, A.},
  journal = {Wave Motion},
  volume = {129},
  pages = {103332},
  doi = {10.1016/j.wavemoti.2024.103332},
  year = {2024},
  publisher = {Elsevier},
}

@article{Zheludev2010,
  title = {The Road Ahead for Metamaterials},
  volume = {328},
  issn = {1095-9203},
  url = {http://dx.doi.org/10.1126/science.1186756},
  doi = {10.1126/science.1186756},
  number = {5978},
  journal = {Science},
  publisher = {American Association for the Advancement of Science (AAAS)},
  author = {Zheludev,  N. I.},
  year = {2010},
  month = apr,
  pages = {582–583},
}

@article{Ma2016,
  title = {Acoustic metamaterials: From local resonances to broad horizons},
  volume = {2},
  issn = {2375-2548},
  url = {http://dx.doi.org/10.1126/sciadv.1501595},
  doi = {10.1126/sciadv.1501595},
  number = {2},
  journal = {Science Advances},
  publisher = {American Association for the Advancement of Science (AAAS)},
  author = {Ma, G. and Sheng, P.},
  year = {2016},
  month = Feb,
}

@article{Mass_spring_review,
  author = {Ostoja-Starzewski , M. },
  title = {{Lattice models in micromechanics }},
  journal = {Appl. Mech. Rev.},
  fjournal = {Applied Mechanics Reviews},
  volume = {55},
  number = {1},
  pages = {35-60},
  year = {2002},
  month = {01},
  issn = {0003-6900},
  doi = {10.1115/1.1432990},
  eprint = {},
}

@article{Nieves_21,
  author = {Nieves, M. J. and Carta, G. and Pagneux, V. and Brun, M.},
  title = {Directional Control of {R}ayleigh Wave Propagation in an Elastic Lattice by Gyroscopic Effects},
  journal = {Front. mater.},
  fjournal = {Frontiers in Materials},
  volume = {7},
  year = {2021},
  doi = {10.3389/fmats.2020.602960},
  issn = {2296-8016},
}

@book{Strikwerda2004,
  title = {Finite Difference Schemes and Partial Differential Equations, Second Edition},
  isbn = {9780898717938},
  url = {http://dx.doi.org/10.1137/1.9780898717938},
  doi = {10.1137/1.9780898717938},
  publisher = {Society for Industrial and Applied Mathematics},
  author = {Strikwerda, J. C.},
  year = {2004},
  month = Jan,
}

@article{ChaumontFrelet2018,
  title = {High-frequency behaviour of corner singularities in {H}elmholtz problems},
  volume = {52},
  issn = {1290-3841},
  url = {http://dx.doi.org/10.1051/m2an/2018031},
  doi = {10.1051/m2an/2018031},
  number = {5},
  journal = {ESAIM: Mathematical Modelling and Numerical Analysis},
  publisher = {EDP Sciences},
  author = {Chaumont-Frelet, T. and Nicaise, S.},
  year = {2018},
  month = Sept,
  pages = {1803–1845},
}

@article{SHARMA2017,
  title = {Continuum limit of discrete {S}ommerfeld problems on square lattice},
  volume = {42},
  issn = {0973-7677},
  url = {http://dx.doi.org/10.1007/s12046-017-0636-6},
  doi = {10.1007/s12046-017-0636-6},
  number = {5},
  journal = {Sādhanā},
  publisher = {Springer Science and Business Media LLC},
  author = {Sharma, B. L.},
  year = {2017},
  month = Apr,
  pages = {713–728},
}

@article{CRIGHTON200151,
  title = {Asymptotic factorization of {Wiener–Hopf} kernels},
  journal = {Wave Motion},
  volume = {33},
  number = {1},
  pages = {51-65},
  year = {2001},
  issn = {0165-2125},
  doi = {https://doi.org/10.1016/S0165-2125(00)00063-9},
  url = {https://www.sciencedirect.com/science/article/pii/S0165212500000639},
  author = {D.G. Crighton},
}

@book{Khovanskii2014,
  title = {Topological {G}alois Theory: Solvability and Unsolvability of Equations in Finite Terms},
  isbn = {9783642388712},
  issn = {2196-9922},
  url = {http://dx.doi.org/10.1007/978-3-642-38871-2},
  doi = {10.1007/978-3-642-38871-2},
  journal = {Springer Monographs in Mathematics},
  publisher = {Springer Berlin Heidelberg},
  author = {Khovanskii, A.},
  year = {2014},
}

@article{Schwarzschild1901,
  title = {Die Beugung und Polarisation des Lichts durch einen Spalt. I},
  volume = {55},
  issn = {1432-1807},
  url = {http://dx.doi.org/10.1007/BF01444971},
  doi = {10.1007/bf01444971},
  number = {2},
  journal = {Mathematische Annalen},
  publisher = {Springer Science and Business Media LLC},
  author = {Schwarzschild, K.},
  year = {1901},
  month = June,
  pages = {177–247},
}

@article{Shanin2003a,
  title = {Diffraction on a Slit: Some Properties of {Schwarzschild’s} Series},
  volume = {117},
  issn = {1573-8795},
  url = {http://dx.doi.org/10.1023/A:1024639429929},
  doi = {10.1023/a:1024639429929},
  number = {2},
  journal = {Journal of Mathematical Sciences},
  publisher = {Springer Science and Business Media LLC},
  author = {Shanin, A. V.},
  year = {2003},
  month = Sept,
  pages = {4034–4048},
}

@article{Kisil2018,
  title = {An Iterative {Wiener--Hopf} Method for Triangular Matrix Functions with Exponential Factors},
  volume = {78},
  issn = {1095-712X},
  url = {http://dx.doi.org/10.1137/17M1136304},
  doi = {10.1137/17m1136304},
  number = {1},
  journal = {SIAM Journal on Applied Mathematics},
  publisher = {Society for Industrial & Applied Mathematics (SIAM)},
  author = {Kisil, A. V.},
  year = {2018},
  month = Jan,
  pages = {45–62},
}

@article{Korolkov2024,
  title = {The {Wiener--Hopf} perspective on embedding formula: reusing solutions of boundary value problems},
  volume = {12},
  issn = {2054-5703},
  url = {http://dx.doi.org/10.1098/rsos.241782},
  doi = {10.1098/rsos.241782},
  number = {7},
  journal = {Royal Society Open Science},
  publisher = {The Royal Society},
  author = {Korolkov,  A. I. and Kisil,  A. V.},
  year = {2025},
  month = July,
}

@article{Shanin2015a,
  title = {Diffraction by an impedance strip II. Solving {Riemann–Hilbert} problems by {OE}-equation method},
  volume = {68},
  issn = {1464-3855},
  url = {http://dx.doi.org/10.1093/qjmam/hbv011},
  doi = {10.1093/qjmam/hbv011},
  number = {3},
  journal = {The Quarterly Journal of Mechanics and Applied Mathematics},
  publisher = {Oxford University Press (OUP)},
  author = {Shanin, A. V. and Korolkov, A. I.},
  year = {2015},
  month = July,
  pages = {341–362},
}

@book{Ronveaux1995,
  editor = {Ronveaux, A.},
  title = {{Heun's} Differential Equations},
  publisher = {Oxford University Press},
  year = {1995},
}

@book{SlavyanovLay2000,
  author = {Slavyanov, S. Yu. and Lay, W.},
  title = {Special Functions: A Unified Theory Based on Singularities},
  publisher = {Oxford University Press},
  year = {2000},
}

@book{Grisvard1985,
  author = {Grisvard, P.},
  title = {Elliptic Problems in Nonsmooth Domains},
  publisher = {Pitman},
  address = {Boston},
  year = {1985},
  series = {Monographs and Studies in Mathematics},
  volume = {24},
}

@book{Dauge1988,
  author = {Dauge, M.},
  title = {Elliptic Boundary Value Problems on Corner Domains: Smoothness and Asymptotics of Solutions},
  series = {Lecture Notes in Mathematics},
  volume = {1341},
  publisher = {Springer},
  address = {Berlin},
  year = {1988},
}

@article{Cai2001,
  title = {A Finite Element Method Using Singular Functions for the {Poisson} Equation: Corner Singularities},
  volume = {39},
  issn = {1095-7170},
  url = {http://dx.doi.org/10.1137/S0036142999355945},
  doi = {10.1137/s0036142999355945},
  number = {1},
  journal = {SIAM Journal on Numerical Analysis},
  publisher = {Society for Industrial & Applied Mathematics (SIAM)},
  author = {Cai, Z. and Kim, S.},
  year = {2001},
  month = Jan,
  pages = {286–299},
}

@misc{github_ODE,
  author       = {{Mathematics-of-Waves-and-Materials-MWM}},
  title        = {{ODE} for a strip on a square lattice},
  howpublished = {\url{https://github.com/Mathematics-of-Waves-and-Materials-MWM/ODE-for-a-strip-on-a-lattice}},
  year         = {2026},
  note         = {GitHub repository, accessed September 28, 2026}
}

@article{Korolkov2026,
  title = {Embedding formulae for diffraction problems on square lattices},
  volume = {482},
  issn = {1471-2946},
  url = {http://dx.doi.org/10.1098/rspa.2026.0362},
  doi = {10.1098/rspa.2026.0362},
  number = {2349},
  journal = {Proceedings of the Royal Society A Mathematical Physical and Engineering Science},
  publisher = {The Royal Society},
  author = {Korolkov, A. I. and Kisil, A. V.},
  year = {2026},
  month = Nov,
}

@book{Ufimtsev2003,
  author = {Ufimtsev, P. Ya.},
  title = {Theory of Edge Diffraction in Electromagnetics},
  publisher = {Tech Science Press},
  address = {Encino, California},
  year = {2003},
  isbn = {0-9657001-7-8},
  note = {Edited by Andrew J. Terzuoli, Jr.; translated by Richard D. Moore},
}
\bibliographystyle{unsrt}

\appendix

\section{Restrictions arising from the absence of logarithmic behaviour}
\label{app:a}
Consider the matrix ODE
\begin{equation}
\label{eq:ODE_lattices_app}
\frac{d}{ds}\rmV(s) = \rmK(s)\rmV(s).
\end{equation}
Let it have a Fuchsian singular point at $s=0$ with characteristic exponents \(\mu_1\) and \(\mu_2\), and suppose that their difference 
\[ 
M = \mu_2-\mu_1 
\] 
is a positive integer. We seek a solution in a neighbourhood of \(s=0\) in the form of a Frobenius series, 
\[ 
\rmV(s) = s^{\mu_1} \sum_{j=0}^{\infty} \rmV_j s^j. 
\]
Expand the coefficient $\rmK$ as
\[
\rmK = \sum_{j=0}^\infty \rmK_j s^{j-1}.
\]
Substituting the Frobenius series into \eqref{eq:ODE_lattices_app} and collecting terms of equal powers of \(s\), we obtain the following sequence of equations for the coefficients \(\rmV_j\):
\begin{equation}
\label{eq:iterations}
(\rmK_0 - (\mu_1 + \ell)\rmI)\rmV_l = -\sum_{j=1}^l \rmK_j \rmV_{\ell-j}, \quad \ell = 0,1,2,\ldots.
\end{equation}
Note, that when $\ell=M$ 
\[
\det(\rmK_0 - (\mu_1 + M)\rmI)=0,
\]
since \(\mu_2=\mu_1+M\), and $\mu_2$ is the eigenvalue of $\rmK_0$. Consequently, the coefficient \(\rmV_M\) cannot be determined uniquely from the corresponding recurrence relation. Diagonalising (\ref{eq:iterations}), the following solvability condition can be esablished:
\begin{equation}
\label{eq: log_terms_restriction}
\left\{\rmB^{-1}\sum_{j=1}^M \rmK_j \rmV_{M-j}\right\}_2 = 0, 
\end{equation}
where \(\rmB\) is the matrix whose columns are the eigenvectors of \(\rmK_0\),
\[
\rmK_0 = \rmB
\begin{pmatrix}
 \mu_1 & 0\\
 0 & \mu_2
\end{pmatrix}
\rmB^{-1},
\]
and $\{\cdot\}_j$ stands for the $j$-th component of a vector. Indeed, 
\[
\rmK_0 - (\mu_1 + M)\rmI) = \rmB
\begin{pmatrix}
 \mu_1-\mu_2 & 0\\
 0 & 0
\end{pmatrix}
\rmB^{-1}.
\]
Substituting the latter into the left-hand side of (\ref{eq:iterations}), and then multiplying the resulting equation by $\rmB^{-1}$, we immediately obtain (\ref{eq:log_resctriction}).
Applying the condition \eqref{eq: log_terms_restriction} to equation~\eqref{eq:ODE_lattices}, we obtain
\begin{align}
\label{eq:log_resctriction}
\left\{\rmB_3^{-1}\sum_{j=1}^M \tilde \rmK_j \tilde\rmV_{M-j}\right\}_2 = 0,\quad M = 2N-1.\\
\tilde \rmK_{j+1} = -\sum_{\ell=1}^2 \left(\rmK^{i\ell}(\eta_{i\ell})^{-j-1}+\rmK^{o\ell}(\eta_{ol})^{-j-1}\right), \quad j = 0,\ldots, M-1\\
\tilde\rmV_\ell = -(\rmG - (-N+1 + \ell)\rmI)^{-1}\sum_{j=1}^\ell \tilde\rmK_j \tilde\rmV_{\ell-j},\quad \ell = 1,\ldots,M-1,
\end{align}
\[
\tilde\rmV_0 = 
\begin{pmatrix}
1 \\
g
\end{pmatrix}.
\]
Although the resulting condition appears rather cumbersome, it nevertheless provides an explicit relation between the unknown parameters $\alpha_j$.

\section{Relationship between monodromy data and connection matrices}
\label{app:B}
In our analysis, we make use of two closely related but distinct objects: connection matrices and monodromy matrices. A connection matrix relates two local fundamental solutions defined in the neighbourhoods of different points, whereas a monodromy matrix describes how a given solution transforms after analytic continuation around a singular point.
We now introduce these notions in a more formal way.

\begin{figure}
    \centering
    \includegraphics[width=0.5\linewidth]{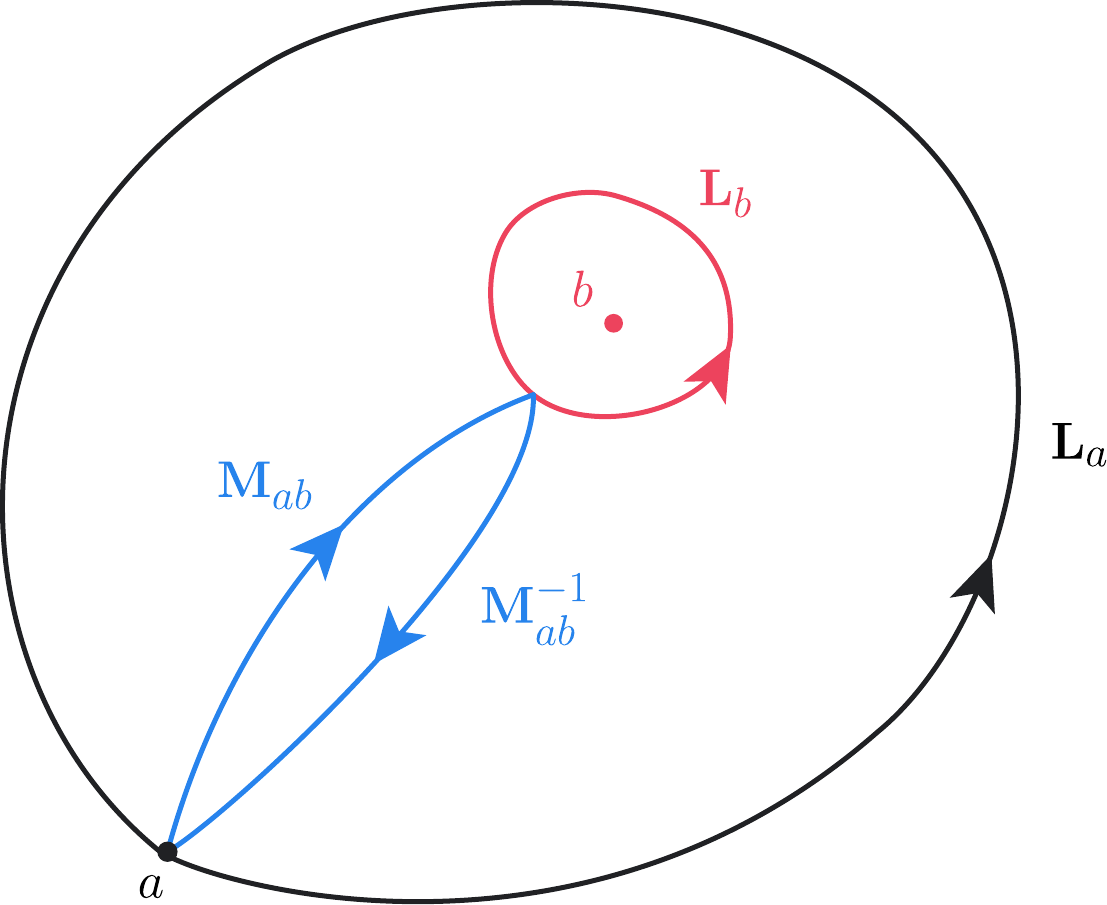}
    \caption{Illustration of relation (\ref{eq:loops_rel}) between connection and monodromy matrices}
    \label{fig:loops}
\end{figure}

Consider a differential equation of the form \eqref{eq:ODE_lattices}. Let \(a\) be a regular point of the equation and \(b\) a singular point (either regular singular or resonant without logarithmic terms). Let \(\rmY_a\) and \(\rmY_b\) be suitably normalised fundamental solutions defined in some neighbourhoods of \(a\) and \(b\), respectively. The connection matrix \(\rmM_{ab}\) is then defined by
\[
\rmY_a(z) = \rmY_b(z)\rmM_{ab}.
\]
Let \(\gamma\) be a positively oriented loop encircling the singular point \(b\). The corresponding monodromy matrices \(\rmL_a\) and \(\rmL_b\) are defined through the analytic continuations
\[
\rmY_a \overset{\gamma}{\mapsto} \rmY_a\rmL_{a},\qquad \rmY_b \overset{\gamma}{\mapsto} \rmY_b\rmL_{b}.
\]
It follows immediately that
\begin{equation}
\label{eq:loops_rel}
\rmL_a = \rmM_{ab}^{-1}\rmL_b\rmM_{ab}.    
\end{equation}
This relation is illustrated schematically in Figure~\ref{fig:loops}.

If \(\rmY_b\) is a Frobenius fundamental matrix associated with the singular point \(b\), then
\begin{equation}
\label{eq:loops_rel_diag}
\rmL_a = \rmM_{ab}^{-1}
\begin{pmatrix} 
\exp\{2\pi i\mu_1\} & 0\\ 0 & \exp\{2\pi i\mu_2\} 
\end{pmatrix}
\rmM_{ab},    
\end{equation}
where \(\mu_1\) and \(\mu_2\) are the characteristic exponents of \(b\). Consequently, the connection matrix \(\rmM_{ab}\) can be recovered from the eigenvectors of \(\rmL_a\).

In the resonant case without logarithmic terms, the relation \eqref{eq:loops_rel} becomes trivial whenever the exponents are integers, since then \[ \rmL_a=\rmL_b=\rmI. \] Nevertheless, the connection matrix \(\rmM_{ab}\) may still be nontrivial.

\section{Ordered exponential notation}
\label{app:OE}
Introduce the following notation.
Consider the matrix ODE (\ref{eq:ODE_lattices_app}) defined along a contour $\gamma$ with starting point $\tau_1$ and end point $\tau_2$. Let the
initial condition have the form
\[
{\rmU}(\tau_1) = {\rm I}.
\]
The OE notation is defined as follows:
\begin{equation}
{\rmOE}\left[ \int_\gamma {\rmK} (\tau)\, d\tau  \right]
\equiv
{\rmU} (\tau_2).
\label{eq1102}
\end{equation}

The following properties are obvious:
\begin{itemize}
\item  If $-\gamma$ is the contour $\gamma$ passed in the opposite direction, then
\begin{equation}
{\rmOE}\left[\int_{-\gamma} {\rmK} (\tau)\, d\tau  \right]
=\left(
{\rmOE}_{\gamma}\left[\int_{\gamma} {\rmK} (\tau)\, d\tau  \right]
\right)^{-1}.
\label{eq1103}
\end{equation}

\item If $\gamma$ is a concatenation of $\gamma_1$ and $\gamma_2$ ($\gamma_1$ is the first) then
\begin{equation}
{\rmOE}\left[\int_{\gamma} {\rmK} (\tau)\, d\tau  \right]
=
{\rmOE}\left[\int_{\gamma_2} {\rmK} (\tau)\, d\tau  \right]
{\rmOE}\left[\int_{\gamma_1} {\rmK} (\tau)\, d\tau  \right].
\label{eq1104}
\end{equation}
\end{itemize}


\end{document}